\documentclass{article}

\PassOptionsToPackage{hyphens}{url}
\usepackage{voxnexus}

\usepackage[T1]{fontenc}
\usepackage{hyperref}
\usepackage{url}

\usepackage{booktabs}
\usepackage{amsmath}
\usepackage{amsfonts}
\usepackage{microtype}
\usepackage{multirow}
\usepackage{array}
\usepackage[numbers,sort&compress]{natbib}
\usepackage{placeins}
\usepackage[capitalise]{cleveref}

\newcommand{\Name}{VoxNexus-ASR-v1}
\newcommand{\NameZh}{VoxNexus-ASR-zh-28M-v1}
\newcommand{\NameEn}{VoxNexus-ASR-en-24M-v1}
\newcommand{\Bench}{Open VN}

\renewcommand{\ReportTitle}{\Name: Compact On-Device Streaming Speech Recognition}
\renewcommand{\ReportShort}{\Name: Compact On-Device Streaming Speech Recognition}
\renewcommand{\ReportTeam}{Mingjie Chen, Hengyao Bao, Xiao Li, Yuanzhong Zheng, Gongfan Cao, Jin Chen, Peng Shen, Zebiao Zhou, Youhai Jiang, Xuemin Zhao, Dong Yu}
\renewcommand{\ReportByline}{%
  Mingjie Chen\textsuperscript{1}, Hengyao Bao\textsuperscript{1}, Xiao Li\textsuperscript{1},
  Yuanzhong Zheng\textsuperscript{1}, Gongfan Cao\textsuperscript{1}, Jin Chen\textsuperscript{1},\\
  Peng Shen\textsuperscript{1}, Zebiao Zhou\textsuperscript{1}, Youhai Jiang\textsuperscript{1},
  Xuemin Zhao\textsuperscript{1}, Dong Yu\textsuperscript{2}}
\renewcommand{\ReportAffiliations}{%
  \textsuperscript{1}VoxNexus, Singapore\\
  \textsuperscript{2}Independent Researcher, USA}
\renewcommand{\ReportContact}{\texttt{%
  \{mingjie.chen, hengyao.bao, xiao.li, yuanzhong.zheng, gongfan.cao, jin.chen,\\
  peng.shen, zebiao.zhou, youhai.jiang, xuemin.zhao\}@voxnexus.ai, dongyu@ieee.org}}
\renewcommand{\ReportStatus}{Technical Report}
\renewcommand{\ReportDate}{December 2026}
\renewcommand{\ReportKeywords}{speech recognition, streaming ASR, on-device inference, Zipformer, benchmark, Chinese Mandarin, English}

\begin{document}
\ReportFront

\begin{abstract}
Automatic speech recognition (ASR) faces a dual divide in deployment and evaluation: cloud APIs incur recurring costs and require connectivity, server-scale models exceed mobile budgets, and both mainstream benchmarks and compact on-device models remain skewed toward clean read speech---leaving noisy, far-field, accented, code-switched, and child/senior speech underserved. We show that sub-30M models can narrow this accuracy gap across diverse real-world domains while running faster than real time even on budget phones. We make three contributions: (1) we release \NameZh{} and \NameEn{}, open-weight Zipformer transducers supporting both causal streaming and full-context offline decoding from a single set of weights; (2) we open-source \textbf{\Bench{}}, a broad-domain unified Chinese Mandarin and English ASR benchmark (47 components, $\approx$1,246\,h) scoring 115 streaming and offline configurations across on-device, server-scale, and cloud systems under one protocol; and (3) we profile on-device efficiency across six retail phones down to a 2\,GB, 32-bit entry device. On \Bench{}, our models reach 12.76\% Chinese Mandarin CER and 13.09\% English WER in 0.96\,s streaming mode---outperforming 154M X-ASR at the same 0.96\,s chunk, 809M Whisper large-v3-turbo, and 4.4B X2Streaming-ASR (at its native 0.08\,s chunk)---and 11.35\% / 11.81\% offline (also surpassing 980M Canary-1B-v2 on English), with the widest relative gains outside clean read speech. On the official nine-set Open ASR Leaderboard (v1.19.1, seven public plus two private sets), \NameEn{} reaches 8.38\% offline (9.41\% streaming) WER---8.03\% / 9.00\% on the seven public sets---surpassing 980M Canary-1B-v2 (8.43\%) and 809M Whisper large-v3-turbo (8.75\%) and placing on the official Pareto frontier. Across all six phones, quantized exports run faster than real time on open-source runtimes, while the VoxNexus-proprietary engine reaches 7.5--185$\times$ real time with sub-second English first-word latency. Models and exports (ONNX and 8-bit MNN) are available at \url{https://huggingface.co/collections/voxnexusai/voxnexus-asr}, and \Bench{} is open-sourced at \url{https://github.com/VoxNexusAI/voxnexus-asr-bench}.
\end{abstract}

\section{Introduction}

Running speech recognition locally on a phone keeps audio private on the device, works reliably without a network connection, and eliminates the recurring per-hour fees of cloud ASR APIs. Everyday mobile applications---always-on voice assistants, voice keyboards, live captions, and meeting notes---operate in noisy rooms, far-field conversations, diverse accents, and code-switched speech, and require continuous causal streaming with sub-second response times even on budget 2\,GB, 32-bit entry-level phones sharing tight CPU and memory budgets with foreground apps.

\begin{figure}[t!]
  \centering
  \includegraphics[width=0.84\linewidth]{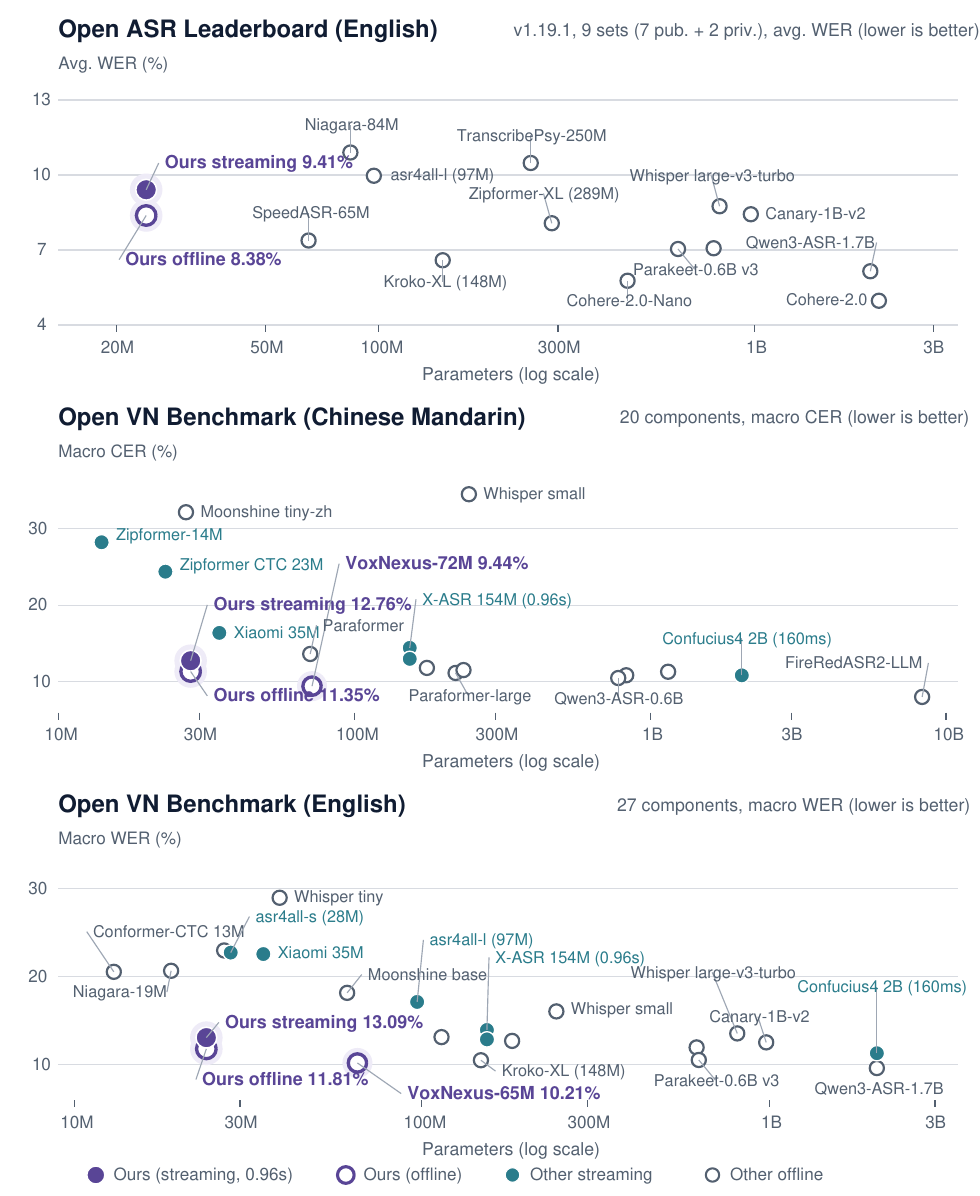}
  \caption{\NameZh{} (28M) and \NameEn{} (24M) push the lower-left accuracy--size Pareto frontier across all three benchmarks, matching or surpassing models with 4--40$\times$ more parameters (selected models shown; see \cref{tab:openasr-cmp,tab:openvn-streaming-main,tab:openvn-offline-main,tab:openvn-offline-en,app:effect-openvn} for all configurations). Top: official nine-set average WER of \NameEn{} on the Open ASR Leaderboard (v1.19.1 snapshot, seven public plus two private test sets). Middle: \Bench{} Chinese Mandarin macro-averaged CER across 20 components (both 0.96\,s and 1.92\,s X-ASR points shown). Bottom: \Bench{} English macro-averaged WER across 27 components (both 0.96\,s and 1.92\,s X-ASR points shown). Models above 3B parameters (10B for Chinese Mandarin) or above the plotted y-axis ceiling lie outside the view. Filled markers denote streaming models; hollow markers denote offline or whole-utterance evaluations; purple markers denote our models.}
  \label{fig:teaser}
\end{figure}

Although open-weight ASR has advanced rapidly, recent gains have concentrated on server-scale offline and speech-LLM models with 0.6B--30B+ parameters (\cref{tab:openasr-cmp,tab:openvn-offline-main,tab:openvn-offline-en}) and are still predominantly measured on clean read speech or narrow single-language offline leaderboards (such as the English Open ASR Leaderboard). Compact models that run comfortably on phones remain far behind, and even many large models degrade sharply outside clean read audio: on \Bench{} Chinese Mandarin, streaming baselines at $\le$35M parameters lag sharply---Xiaomi Zipformer Small (35M) scores 16.39\% CER, Zipformer-14M (zh) scores 28.22\%, and Moonshine streaming-tiny-zh (27M) scores 32.85\% (while offline Paraformer reaches 13.64\%). At the same time, existing public benchmarks rarely combine broad multi-domain Chinese Mandarin and English coverage with unified streaming--offline evaluation and real-phone efficiency profiling.

Rather than proposing a bespoke architecture, we retain the proven Zipformer~\cite{yao2024zipformer} and focus on data curation, unified streaming--offline training, weight averaging, and production-grade deployment. Across all three accuracy-versus-size frontiers in \cref{fig:teaser}---Open ASR English (top), \Bench{} Chinese Mandarin (middle), and \Bench{} English (bottom)---our models push the lower-left Pareto frontier well below existing compact systems, achieving accuracy that matches or surpasses models with 4--40$\times$ more parameters while staying under 30M (with our proprietary 65M--72M reference models pushing the offline frontier even further, to 9.44\% Chinese Mandarin CER and 10.21\% English WER).

Together, our three contributions show that on-device ASR can run smoothly on low-compute, entry-level hardware while matching or rivaling server-scale models an order of magnitude larger---pairing compact unified models with a benchmark that exposes real-world failure modes and real-phone profiling that validates deployment cost:
\begin{enumerate}
  \item \textbf{Pareto-frontier sub-30M open models.} We openly release \NameZh{} (28M parameters, 28.3\,MiB INT8) and \NameEn{} (24M parameters, 26.0\,MiB INT8), each supporting 0.96\,s causal streaming and full-context offline decoding from a single set of weights, with FP32/INT8 ONNX and 8-bit MNN exports on Hugging Face (\cref{fig:teaser,sec:results}):
  \begin{itemize}
    \item \emph{Open ASR English (official 9 sets, v1.19.1):} \textbf{8.38\% offline / 9.41\% streaming WER} (8.03\% / 9.00\% on the 7 public sets)---placing on the official Pareto frontier and outperforming 980M Canary-1B-v2 (8.43\%), 809M Whisper large-v3-turbo (8.75\%), and 97.0M asr4all-l (9.97\%), with 0.96\,s streaming also surpassing 4.43B Voxtral-Mini-4B-Realtime (9.72\%) and 7.81B omniASR-LLM-7B-v2 (9.51\%).
    \item \emph{\Bench{} overall (20 Chinese Mandarin / 27 English components):} \textbf{12.76\% / 13.09\% streaming} and \textbf{11.35\% / 11.81\% offline}---beating matched-chunk 154M X-ASR (14.44\% / 13.96\%) by 1.68 / 0.87 points, 266M Moonshine streaming-medium (18.98\% English) by 5.89 points, 27M Moonshine streaming-tiny-zh (32.85\% Chinese Mandarin) by 20.09 points, and all $\le$35M streaming baselines by 3.63+ / 9.50+ points, while rivaling 220M Paraformer-large (11.16\%, Chinese Mandarin) and beating 980M Canary-1B-v2 (12.55\%, English) offline.
    \item \emph{Multi-domain robustness (English):} On noisy/far-field conversation (\cref{tab:scenario}), \NameEn{} reaches 16.21\% offline / 17.75\% streaming WER (vs.\ 19.32\% for Canary-1B-v2 and 21.42\% for Whisper large-v3-turbo); on far-field \emph{MMCSG-far}, offline 19.77\% outperforms 2.04B Qwen3-ASR-1.7B (21.71\%), 2.07B Cohere Transcribe (23.42\%), and Whisper large-v3-turbo (43.10\%), while streaming 22.02\% leads every listed streaming baseline.
    \item \emph{Multi-domain robustness (Chinese Mandarin):} In 0.96\,s streaming mode, \NameZh{} beats both matched-chunk 154M X-ASR and 4.43B X2Streaming-ASR across conversation (17.01\%), accents (10.73\%), code-switching (9.75\%), and child/senior speech (15.20\%); offline, it also beats 220M Paraformer-large on conversation (15.16\% vs.\ 15.86\%) and code-switching (8.79\% vs.\ 9.59\%).
  \end{itemize}
  \item \textbf{The open-source \Bench{} unified benchmark.} We open-source \Bench{} (\url{https://github.com/VoxNexusAI/voxnexus-asr-bench}), a broad-domain unified Chinese Mandarin and English ASR benchmark (\cref{sec:openvn,app:effect-openvn}):
  \begin{itemize}
    \item \emph{Scale \& domain breadth:} \textbf{47 components (116 evaluation units, $\approx$1,246\,h)}---5.6$\times$ larger in English than the seven public Open ASR sets and 5.9$\times$ larger in Chinese Mandarin than SpeechIO---spanning read speech, noisy/far-field conversations, heavy accents, domain-specific content, code-switching, and child/senior speech.
    \item \emph{Unified evaluation:} Standardized results across 38 Chinese Mandarin and 77 English configurations spanning streaming and offline decoding across on-device, server-scale, and cloud systems under one reproducible protocol.
  \end{itemize}
  \item \textbf{Smooth real-time execution on low-compute devices.} Showing that server-scale accuracy does not require flagship or cloud hardware, we profile six retail phones down to a 2\,GB, 32-bit entry device (TECNO POP 7; \cref{sec:efficiency}):
  \begin{itemize}
    \item \emph{Throughput:} Released quantized exports run faster than real time on open-source runtimes (\texttt{VoxNexus-sherpa-mnn} and stock \texttt{sherpa-onnx}), outpacing offline 234M SenseVoiceSmall on POP 7 while completing all utterances (0.3856 vs.\ 0.8611 RTF, 100 vs.\ 47/100 completed). With the VoxNexus-proprietary engine, our models reach \textbf{7.5--185$\times$ real time} (streaming RTF 0.0054--0.0986 Chinese Mandarin at 0.96\,s, 0.0059--0.1326 English at 0.32\,s)---\textbf{3.0--9.2$\times$ faster} than offline SenseVoiceSmall in Chinese Mandarin (3.8--7.3$\times$ faster in English) and 4.6--4.7$\times$ faster than offline 61M Moonshine Base v2 on POP 7.
    \item \emph{Latency \& footprint:} On the 0.32\,s proprietary English build, causal streaming outputs and commits its first word in \textbf{0.81--0.84\,s}---1.3--1.6$\times$ faster than the first tentative word and 3.7--4.6$\times$ faster than the first stable word of sliding-window Cactus Whistle~\cite{cactus2026whistle}---while the released 0.96\,s INT8 ONNX export on stock \texttt{sherpa-onnx} commits its first word in 1.16\,s on iPhone 16 Pro. Across both languages, the proprietary builds initialize in 2.4--16.4\,ms within 16--145\,MiB peak memory.
  \end{itemize}
\end{enumerate}

\section{Related Work}

\paragraph{Efficient speech encoders.} Conformer combines convolution and self-attention~\cite{gulati2020conformer}; Squeezeformer and FastConformer reduce computation through temporal downsampling~\cite{kim2022squeezeformer,rekesh2023fastconformer}. Zipformer runs encoder stacks at different frame rates, processing longer context at lower rates~\cite{yao2024zipformer}. Moonshine designs small models for live transcription and voice commands~\cite{jeffries2024moonshine}. We use the Zipformer unchanged and focus on training and deployment.

\paragraph{On-device recognition and the small-model accuracy gap.} Streaming end-to-end recognition on mobile devices has long been a core industrial problem~\cite{he2019streaming}, and open runtimes such as sherpa-onnx~\cite{sherpaonnx} have lowered the barrier to deploying models on phones. In practice, however, mobile deployment faces a sharp trade-off: applications such as voice input, live captions, and assistants must run continuously on mid-range and entry-level CPUs (including 2\,GB, 32-bit devices) with fast initialization and sub-second first-word latency while sharing memory and battery with foreground apps. Many recent mobile systems adapt offline models via sliding-window re-decoding (e.g., Cactus Whistle at 55.2M total / 36.3M active parameters), which multiplies compute and delays word stabilization to several seconds. Meanwhile, commonly used open on-device models span 14M--74M parameters---including streaming Zipformers (14M--23M)~\cite{yao2024zipformer}, Moonshine tiny (27M) and base (61M)~\cite{jeffries2024moonshine}, asr4all-s (28.2M)~\cite{asr4all}, Xiaomi Zipformer Small ($\approx$35M), and Whisper tiny (39M) and base (74M)~\cite{radford2023whisper}---yet degrade sharply on conversational, accented, and code-switched speech, while stronger streaming references such as X-ASR-zh-en require roughly 154M parameters. By contrast, \NameZh{} and \NameEn{} have only 28M and 24M parameters---comparable to or smaller than Moonshine tiny, asr4all-s, Xiaomi Zipformer Small, and Whisper tiny, and roughly one-sixth the size of X-ASR---while closing the gap to models with 4--40$\times$ more parameters (\cref{sec:results}).

\paragraph{Larger open-weight and LLM-based ASR models.} Most recent accuracy gains in open-source ASR have been driven by scaling up server-class models (100M to 30B+ parameters) along three lines: non-autoregressive and encoder-only speech foundation models such as Paraformer~\cite{gao2022paraformer}, SenseVoice~\cite{funaudiollm2024}, and OWSM-CTC~\cite{peng2024owsmctc}; FastConformer-based transducer and encoder--decoder systems such as Parakeet TDT 0.6B~\cite{xu2023tdt,sekoyan2025canary}, Canary-1B-v2~\cite{sekoyan2025canary}, Nemotron Speech Streaming 0.6B~\cite{nvidia2025nemotron}, and Whisper large-v3 / large-v3-turbo~\cite{radford2023whisper}; and speech-LLM or multimodal models pairing an audio encoder with a billion-scale language model, including Qwen3-ASR (0.78B--2.04B)~\cite{shi2026qwen3asr}, Qwen3-Omni-30B-A3B~\cite{xu2025qwen3omni}, FireRedASR2-LLM (8.3B)~\cite{xu2026fireredasr2s}, Canary-Qwen-2.5B~\cite{nvidia2025canaryqwen}, Granite-Speech (0.47B--2.31B)~\cite{saon2025granite}, Cohere Transcribe (2.07B)~\cite{cohere2026transcribe}, and Voxtral (4.4B--24B)~\cite{mistral2025voxtral}, alongside billion-scale streaming models such as Confucius4-R2T2 (2.04B)~\cite{confucius4r2t2} and X2Streaming-ASR (4.43B)~\cite{x2streaming2026}. While these systems and commercial cloud APIs (\cref{app:effect-openvn}) set the offline accuracy ceiling (\cref{sec:results}), their compute footprint or recurring API and network requirements do not fit offline mobile workloads. Our work narrows the accuracy gap between sub-30M causal streaming transducers and far larger server-scale models.

\paragraph{Benchmarks.} Existing public benchmarks reflect the same server-offline bias: the Open ASR Leaderboard~\cite{openasrleaderboard} focuses on English offline accuracy and server-GPU throughput, while SpeechIO~\cite{speechio} focuses on Chinese Mandarin offline domains without streaming chunk analysis or mobile profiling, and classic corpora such as LibriSpeech~\cite{panayotov2015librispeech}, AISHELL-1~\cite{bu2017aishell}, and FLEURS~\cite{conneau2023fleurs} cover read speech only. \Bench{} addresses this gap by combining Chinese Mandarin and English multi-scenario coverage (47 components, $\approx$1,246\,h) with unified streaming and offline evaluation; this report additionally measures on-device cost on real phones (\cref{sec:efficiency}).

\section{\Name{} at a Glance}
\label{sec:model}

\begin{table}[htbp]
  \centering
  \caption{Specifications of the released \Name{} models.}
  \label{tab:specs}
  \small
  \setlength{\tabcolsep}{6pt}
  \begin{tabular}{@{}p{0.36\linewidth}p{0.29\linewidth}p{0.29\linewidth}@{}}
    \toprule
    Property & \NameZh{} & \NameEn{} \\
    \midrule
    Language & Chinese Mandarin (incl.\ code-switching) & English \\
    Architecture & \multicolumn{2}{l@{}}{Streaming Zipformer + stateless predictor + RNN-T} \\
    Parameters & 28M & 24M \\
    Vocabulary size & 3,000 & 756 \\
    \midrule
    Released streaming setup & \multicolumn{2}{l@{}}{0.96\,s chunk / 3.84\,s left context} \\
    Sensitivity sweep & \multicolumn{2}{l@{}}{0.32--1.28\,s chunks (\cref{tab:chunk})} \\
    Offline mode & \multicolumn{2}{l@{}}{Same weights, full-context export} \\
    \midrule
    Released ONNX (streaming FP32 / INT8) & 99.6\,MiB / 28.3\,MiB & 90.8\,MiB / 26.0\,MiB \\
    Released MNN (8-bit streaming / offline) & 32.5\,MiB / 35.1\,MiB & 26.9\,MiB / 29.6\,MiB \\
    Hugging Face repository & \href{https://huggingface.co/voxnexusai/VoxNexus-ASR-zh-28M-v1}{\texttt{VoxNexus-ASR-zh-28M-v1}} & \href{https://huggingface.co/voxnexusai/VoxNexus-ASR-en-24M-v1}{\texttt{VoxNexus-ASR-en-24M-v1}} \\
    \bottomrule
  \end{tabular}
\end{table}

\Cref{tab:specs} summarizes the specifications of the two released models.

\paragraph{Architecture.} Each model consists of a convolutional front end, six Zipformer encoder stacks running at different frame rates, a stateless predictor, and an RNN-T joiner, following the original Zipformer with only the model size changed~\cite{yao2024zipformer}. In streaming mode, the model keeps attention caches and convolution states across chunks and emits partial results as audio arrives; in offline mode it consumes the whole utterance. Both modes share the same trained weights and differ only at export time; the public release provides both streaming (0.96\,s) and full-context offline exports in ONNX (FP32 and dynamic INT8) and 8-bit MNN.

\paragraph{Training summary.} Both models are trained with the pruned RNN-T loss~\cite{kuang2022pruned} and an auxiliary CTC objective, using dynamic chunk and context masking so that a single set of weights supports both streaming and offline decoding. Each model is initialized from a language-specific Zipformer pretrained checkpoint, fine-tuned on large-scale multi-scenario speech data, and finalized with weight averaging~\cite{wortsman2022soups}.

\paragraph{Getting started.} The released streaming models run directly with the sherpa-onnx online recognizer:
\begin{verbatim}
import sherpa_onnx
rec = sherpa_onnx.OnlineRecognizer.from_transducer(
    encoder="int8/encoder.onnx", decoder="int8/decoder.onnx",
    joiner="int8/joiner.onnx", tokens="int8/tokens.txt",
    decoding_method="modified_beam_search", max_active_paths=4)
# add blank_penalty=0.6 for Chinese Mandarin; pad 1.5 s tail zeros at EOF
\end{verbatim}
Model weights and model cards are hosted in the collection \url{https://huggingface.co/collections/voxnexusai/voxnexus-asr}, with individual repositories at \url{https://huggingface.co/voxnexusai/VoxNexus-ASR-zh-28M-v1} (Chinese Mandarin) and \url{https://huggingface.co/voxnexusai/VoxNexus-ASR-en-24M-v1} (English). A live comparison demo is hosted at \url{https://huggingface.co/spaces/voxnexusai/voxnexus-asr-demo}, and an open-source cross-platform demo app is available at \url{https://github.com/VoxNexusAI/VoxNexus-ASR-Demo}.

\section{The \Bench{} Benchmark}
\label{sec:openvn}

\paragraph{Motivation.} Most public ASR benchmarks focus on English, read speech, or offline recognition. On-device models instead face real conversations, accented Chinese Mandarin, noisy rooms, code-switching between Chinese Mandarin and English, and the voices of children and older adults. \Bench{} puts these scenarios into one benchmark and scores it with a macro average, so that each component counts equally and no single long dataset dominates the score.

\begin{table}[htbp]
  \centering
  \caption{Composition of \Bench{} (public v1). Duration and utterance counts cover scored utterances only; utterances with an empty normalized reference or audio shorter than 50\,ms are not scored. Chinese Mandarin scores in this report are evaluated on 286,237 scored utterances (42,281 in SpeechIO); the public v1 manifest adds 18 SpeechIO utterances (286,255 total).}
  \label{tab:openvn-comp}
  \small
  \begin{tabular}{lp{0.38\linewidth}p{0.38\linewidth}}
    \toprule
     & Chinese Mandarin & English \\
    \midrule
    Evaluation units & 56 & 60 \\
    Components & 20 & 27 \\
    Duration & $\approx$380.0\,h & $\approx$865.6\,h \\
    Scored utterances & 286,255 & 249,086 \\
    Scenario groups & read, conversation, accent, domain-specific, code-switching, child \& senior & read, conversation, accent, domain-specific, Open ASR \\
    \bottomrule
  \end{tabular}
\end{table}

\paragraph{Composition.} \Cref{tab:openvn-comp} summarizes the benchmark. The 20 Chinese Mandarin components cover AISHELL-1~\cite{bu2017aishell}, THCHS-30~\cite{wang2015thchs30}, and FLEURS~\cite{conneau2023fleurs} (read); WenetSpeech TEST\_NET and TEST\_MEETING~\cite{zhang2022wenetspeech}, MagicData-RAMC~\cite{yang2022magicdataramc}, AliMeeting (near and far field)~\cite{yu2022m2met}, AISHELL-4~\cite{fu2021aishell4}, and AISHELL-5 (near and far field)~\cite{dai2025aishell5} (conversation); the Mandarin Heavy Accent Conversational Speech Corpus~\cite{magichub2022heavyaccent} (accent); SpeechIO~\cite{speechio} and GigaSpeechBench domains~\cite{gigaspeechbench2026} (domain-specific); CS-Dialogue~\cite{zhou2025csdialogue}, TALCS~\cite{li2022talcs}, and ASCEND~\cite{lovenia2022ascend} (code-switching); and ChildTalk~\cite{zhou2026childtalk}, ChildMandarin~\cite{zhou2025childmandarin}, and SeniorTalk~\cite{chen2025seniortalk} (child and senior). The 27 English components cover LibriSpeech test-clean and test-other~\cite{panayotov2015librispeech} and FLEURS~\cite{conneau2023fleurs} (read); Rev16~\cite{radford2023whisper}, AppTek Call-Center Dialogues~\cite{beck2026apptek}, EdAcc~\cite{sanabria2023edacc}, AMI (headset and single distant microphone)~\cite{carletta2005ami}, CHiME-6 close-talk~\cite{watanabe2020chime6}, and MMCSG (wearer and partner)~\cite{zmolikova2024mmcsg} (conversation); AfriSpeech-Dialog general~\cite{sanni2025afrispeechdialog}, Svarah~\cite{javed2023svarah}, ICNALE~\cite{ishikawa2023icnale}, CORAAL~\cite{kendall2023coraal}, and GigaSpeechBench accents~\cite{gigaspeechbench2026} (accent); Earnings-21~\cite{delrio2021earnings21}, NPTEL2020~\cite{ai4bharat2020nptel}, AfriSpeech-Dialog medical~\cite{sanni2025afrispeechdialog}, and GigaSpeechBench domains~\cite{gigaspeechbench2026} (domain-specific); and the seven Open ASR Leaderboard sets~\cite{openasrleaderboard} AMI-Cleaned, Earnings22-Cleaned-AA~\cite{delrio2022earnings22,artificialanalysis2025asr}, GigaSpeech-Cleaned~\cite{chen2021gigaspeech}, SPGISpeech~\cite{oneill2021spgispeech}, Voice Arena Monsoon en-IN~\cite{voicearena2026monsoon}, VoxPopuli-Cleaned-AA~\cite{wang2021voxpopuli,artificialanalysis2025asr}, and URGENT 2024 noisy~\cite{zhang2024urgent} (Open ASR). Most components are used as published; several are segmented or cleaned by us, as detailed in \cref{app:openvn-prep}, which also lists every component with its source, size, and duration (\cref{tab:openvn-comp-zh,tab:openvn-comp-en}).

\paragraph{Comparison with existing benchmarks.} \Cref{tab:benchmark-cmp} contrasts \Bench{} with widely used ASR benchmarks and leaderboards. Existing suites either focus on a single language and offline decoding (ESB~\cite{gandhi2022esb}, Open ASR Leaderboard~\cite{openasrleaderboard}, SpeechIO~\cite{speechio}, WenetSpeech~\cite{zhang2022wenetspeech}), cover read or low-resource speech only (LibriSpeech~\cite{panayotov2015librispeech}, AISHELL-1~\cite{bu2017aishell}, Common Voice~\cite{ardila2020commonvoice}, FLEURS~\cite{conneau2023fleurs}, ML-SUPERB~\cite{shi2023mlsuperb}), evaluate offline robustness without streaming or mobile profiling (GigaSpeechBench~\cite{gigaspeechbench2026}), or profile throughput only on server GPUs and cloud APIs (Open ASR, Artificial Analysis AA-WER~\cite{artificialanalysis2025asr}). In particular, while the Open ASR Leaderboard is widely used as an English reference, its seven public short-form sets ($\approx$155\,h) fall far short of real-world deployment coverage: they are English-only, rely largely on pre-chunked or clean/broadcast speech, omit far-field multi-speaker meetings (e.g., AMI SDM, CHiME-6, MMCSG), broad non-native and regional accent suites (AfriSpeech, Svarah, ICNALE, CORAAL), code-switching, and child and senior speech, and profile throughput only on server GPUs under offline-primary decoding. \Bench{} retains all seven Open ASR public sets as an Open ASR subset (decoding Earnings-22 as full calls), expands English coverage 5.6$\times$ (27 components, $\approx$865.6\,h) and adds 20 Chinese Mandarin components ($\approx$380.0\,h, totaling $\approx$1,246\,h across 47 components and 116 evaluation units), covers these underrepresented real-world scenarios, and scores both streaming and offline decoding across on-device, server-scale, and cloud systems under the same protocol; on-device efficiency is measured separately on real phones (\cref{sec:efficiency}).

\begin{table}[htbp]
  \centering
  \caption{Comparison of \Bench{} with widely used ASR benchmarks and leaderboards. Open ASR refers to the official English short-form track (seven public sets plus two private sets in v1.19.1; \Bench{} retains the seven public sets, $\approx$155\,h); ESB hours reflect its 8 core English test sets; FLEURS hours reflect the Chinese Mandarin and English test splits combined; Common Voice shows the English test split used in ESB.}
  \label{tab:benchmark-cmp}
  \small
  \resizebox{\linewidth}{!}{%
  \begin{tabular}{@{}lllllll@{}}
    \toprule
    Benchmark & Lang. & Subsets / units & Test hours & Scenario coverage & Streaming & On-device \\
    \midrule
    LibriSpeech (test)~\cite{panayotov2015librispeech} & EN & 2 splits & $\approx$10.7\,h & Read audiobooks & No & No \\
    AISHELL-1 (test)~\cite{bu2017aishell} & ZH & 1 split & $\approx$10.0\,h & Read Chinese Mandarin (clean) & No & No \\
    WenetSpeech (test)~\cite{zhang2022wenetspeech} & ZH & 2 splits & $\approx$38.2\,h & Web media, far-field meetings & No & No \\
    FLEURS (ZH+EN)~\cite{conneau2023fleurs} & 102 (2) & 2 splits & $\approx$4.8\,h & Read Wikipedia & No & No \\
    Common Voice (EN)~\cite{ardila2020commonvoice} & 100+ (1) & 1 split & $\approx$27.0\,h & Crowdsourced read \& accents & No & No \\
    ML-SUPERB~\cite{shi2023mlsuperb} & 143 & 143+ langs & $\approx$45\,h & Multilingual low-resource SSL & No & No \\
    ESB (EN)~\cite{gandhi2022esb} & EN & 8 datasets & $\approx$200\,h & Read, talks, meetings, finance, web & No & No \\
    SpeechIO~\cite{speechio} & ZH & 26+ subsets & $\approx$64.2\,h & News, podcasts, talks, live & Offline-primary & No \\
    GigaSpeechBench~\cite{gigaspeechbench2026} & Multi (ZH+EN+) & 5 modules & 680\,h & Domains, accents, dialects, age, low-res & No & No \\
    Artificial Analysis (AA-WER)~\cite{artificialanalysis2025asr} & EN & 3 sets (v2) & $\approx$8.0\,h & Agent dialogs, parliament, earnings & API streaming & Cloud API \\
    Open ASR (EN)~\cite{openasrleaderboard} & EN & 7 pub.\ + 2 priv. & $\approx$155\,h (pub.) & Read, meetings, earnings, web, priv. & Offline-primary & Server GPU \\
    \midrule
    \VNFocus{\Bench{} (Ours)} & \textbf{ZH+EN} & \textbf{47 comp.\ (116 units)} & \textbf{$\approx$1,246\,h} & \textbf{Read, conv., accent, domain, CS, child/senior} & \textbf{Yes (multi-chunk)} & \textbf{Separate test (6 phones)} \\
    \bottomrule
  \end{tabular}}
\end{table}

\paragraph{Scoring.} The error rate is $e = 100\cdot(S+D+I)/N$, with substitutions $S$, deletions $D$, insertions $I$, and $N$ reference units, counted over all scored utterances of an evaluation unit (a corpus-level rate, not a mean of per-utterance rates). Chinese Mandarin is scored by character error rate (CER) and English by word error rate (WER). Each component is scored first (as the arithmetic mean over its evaluation units when a component spans multiple units); the macro average is the unweighted mean over components, and each level is rounded to two decimals before further averaging. Utterances whose normalized reference is empty (3,742 English, 11 Chinese Mandarin) and audio shorter than 50\,ms (2 English, in CHiME-6) are not scored. Recordings longer than the long-form segment window (30\,s for every model) are cut at the lowest-energy 20\,ms frame in the last 40\% of each window, decoded segment by segment, and the joined transcript is scored as one utterance. English text is normalized with the Whisper \texttt{EnglishTextNormalizer} pinned to the September 2025 Open ASR Leaderboard version, with compound words merged during alignment (e.g., \emph{white paper} $=$ \emph{whitepaper}). Chinese Mandarin text goes through the Fun-ASR mixed Chinese--English text normalization and inverse normalization with traditional-to-simplified conversion; each Chinese character and each digit counts as one token, and each English word in code-switched speech counts as one token. For both languages, an unpaired bracket, or a bracketed span longer than ten words, loses only the bracket character in references and hypotheses before normalization, so that a stray bracket cannot delete the rest of a long-form transcript.

\paragraph{Open-source release.} \Bench{} is open-sourced at \url{https://github.com/VoxNexusAI/voxnexus-asr-bench}. No audio or transcripts are redistributed. For every corpus, the repository provides a \texttt{prepare.py} script that converts files downloaded from the official source (pinned to a Hugging Face revision or an archive release) into 16\,kHz mono FLAC and a manifest. Each of the 116 evaluation units is pinned by a fingerprint covering utterance count, total duration, a hash of the reference texts, and a hash of the decoded audio samples; \texttt{verify --audio} checks prepared data against these fingerprints before scoring. The repository also lists reference results for example recipes and the package versions used to produce them.

\paragraph{Leaderboard.} The \Bench{} snapshot contains 38 Chinese Mandarin and 77 English scored model configurations, spanning streaming, offline, and commercial API systems (\cref{sec:results,app:effect-openvn}). Complete results for all configurations are listed in \cref{app:effect-openvn}; the \Bench{} repository (\url{https://github.com/VoxNexusAI/voxnexus-asr-bench}) provides the data preparation scripts, the scoring code, and reference results for example recipes.

\section{Results}
\label{sec:results}

\subsection{Open ASR Leaderboard (English, third-party benchmark)}

\begin{table}[htbp]
  \centering
  \caption{Official WER (\%) of \NameEn{} on the Open ASR Leaderboard v1.19.1 (2026-12-15, nine English short-form test sets: seven public plus two blind private sets). Same weights, FP32, modified beam search with beam 4 (streaming uses cached 0.96\,s chunks with a 1.5\,s tail); the seven public sets cover 69,884 scored utterances (154.57\,h unrounded; individual rounded durations sum to 154.56\,h), while the two private sets are scored blindly by the leaderboard maintainers.}
  \label{tab:openasr}
  \small
  \begin{tabular}{lrrr}
    \toprule
    Test set & Offline $\downarrow$ & Streaming (0.96\,s) $\downarrow$ & Hours \\
    \midrule
    AMI-Cleaned~\cite{carletta2005ami,openasrleaderboard} & 10.96 & 11.53 & 7.98 \\
    Earnings22-Cleaned-AA-chunked~\cite{delrio2022earnings22,artificialanalysis2025asr} & 9.76 & 12.59 & 1.92 \\
    GigaSpeech-Cleaned~\cite{chen2021gigaspeech,openasrleaderboard} & 8.46 & 8.76 & 35.14 \\
    SPGISpeech~\cite{oneill2021spgispeech} & 3.57 & 4.00 & 100.00 \\
    URGENT 2024~\cite{zhang2024urgent} & 15.54 & 16.75 & 1.92 \\
    Voice Arena Monsoon en-IN~\cite{voicearena2026monsoon} & 4.52 & 5.50 & 5.62 \\
    VoxPopuli-Cleaned-AA~\cite{wang2021voxpopuli,artificialanalysis2025asr} & 3.37 & 3.86 & 1.98 \\
    \midrule
    7-set public average (unweighted) & 8.03 & 9.00 & 154.57 \\
    \midrule
    Private (scripted) & 5.41 & 6.70 & -- \\
    Private (conversational) & 13.85 & 14.99 & -- \\
    \midrule
    \textbf{Official 9-set average (unweighted)} & \textbf{8.38} & \textbf{9.41} & -- \\
    \bottomrule
  \end{tabular}
\end{table}

\begin{table}[t!]
  \centering
  \caption{Comparison of \NameEn{} with open-weight models (representative $>$300M models and all distinct $\le$300M live models) on the official Open ASR Leaderboard v1.19.1 (2026-12-15, unweighted nine-set average WER across seven public and two private sets, \%), grouped by parameter tier (descending) and sorted by WER within each tier. All WERs are taken directly from the live v1.19.1 leaderboard under its default evaluation protocol; parameter counts reflect deduplicated total parameters (matching \cref{tab:openvn-offline-main,tab:openvn-offline-en} where shared, and Open ASR Leaderboard values otherwise; $^*$baseline parameter estimate). \NameEn{} is the only $\le$35M model on the live leaderboard and places on the official Pareto frontier in both modes.}
  \label{tab:openasr-cmp}
  \footnotesize
  \renewcommand{\arraystretch}{0.92}
  \begin{tabular}{llrr}
    \toprule
    Tier & Model & Params & WER $\downarrow$ \\
    \midrule
    \multirow{25}{*}{$>$300M}
      & Cohere Transcribe 2.0 & 2.15B & 4.97 \\
      & Cohere Transcribe 2.0 Nano & 460M & 5.77 \\
      & Nemotron-3.5-Transcribe-30B-A4B~\cite{nvidia2026nemotrontranscribe} & 33.7B & 6.13 \\
      & Qwen3-ASR-1.7B~\cite{shi2026qwen3asr} & 2.04B & 6.15 \\
      & granite-speech-5.0-2b~\cite{ibm2026granite502b} & 2.31B & 6.68 \\
      & ARK-ASR-0.6B~\cite{lin2026opd} & 1.15B & 6.75 \\
      & MOSS-Transcribe-Diarize & 909M & 6.91 \\
      & Parakeet TDT 0.6B v2 & 600M$^*$ & 6.93 \\
      & granite-speech-5.0-470m-turboctc-nc~\cite{ibm2026granite50} & 473M & 6.98 \\
      & Parakeet TDT 0.6B v3~\cite{sekoyan2025canary} & 627M & 7.04 \\
      & Qwen3-ASR-0.6B & 780M & 7.07 \\
      & granite-speech-5.0-470m-turboctc & 473M & 7.41 \\
      & Voxtral-Small-24B~\cite{mistral2025voxtral} & 24.0B & 7.44 \\
      & Nemotron Speech Streaming EN 0.6B~\cite{nvidia2025nemotron} & 618M & 7.47 \\
      & Whisper large-v3~\cite{radford2023whisper} & 1.55B & 8.24 \\
      & Voxtral-Mini-3B & 5.0B & 8.32 \\
      & Canary-1B-v2 & 980M & 8.43 \\
      & Whisper large-v3-turbo & 809M & 8.75 \\
      & OWSM-CTC v4 1B~\cite{peng2025owsmv4,peng2024owsmctc} & 1.01B & 9.26 \\
      & omniASR-LLM-7B-v2~\cite{omnilingual2025} & 7.81B & 9.51 \\
      & VibeVoice-ASR~\cite{peng2026vibevoiceasr} & 8.0B & 9.54 \\
      & Voxtral-Mini-4B-Realtime~\cite{mistral2026voxtralrealtime} & 4.43B & 9.72 \\
      & Nemotron 3.5 ASR Streaming 0.6B~\cite{nvidia2026nemotron35} & 638M & 11.09 \\
      & Gemma-4-E4B-it~\cite{gemmateam2026gemma4} & 7.94B & 13.20 \\
      & omniASR-CTC-7B-v2 & 6.51B & 13.28 \\
    \midrule
    \multirow{6}{*}{35--300M}
      & Kroko-ASR-XL-EN-Offline~\cite{banafo2026kroko} & 148M & 6.59 \\
      & SpeedASR-v1-65M & 65M & 7.38 \\
      & Zipformer CR-CTC XL 290M (beam)~\cite{soundsgoodai2026zipformerxl,yao2025crctc} & 289M & 8.07 \\
      & asr4all-l~\cite{asr4all} & 97.0M & 9.97 \\
      & TranscribePsy-250M-EU-sub~\cite{liu2026cafe} & 254M & 10.48 \\
      & niagara-84m~\cite{abr2026niagara} & 84M & 10.90 \\
    \midrule
    \multirow{2}{*}{\VNFocus{Ours ($\le$35M)}}
      & \VNFocus{\NameEn{} (offline)} & \textbf{24M} & \textbf{8.38} \\
      & \VNFocus{\NameEn{} (stream 0.96\,s)} & \textbf{24M} & \textbf{9.41} \\
    \bottomrule
  \end{tabular}
\end{table}

\Cref{tab:openasr} lists the official per-set results from Open ASR Leaderboard v1.19.1 (2026-12-15), and \cref{tab:openasr-cmp} places \NameEn{} alongside live open-weight entries on the same nine-set default average (85 total live models, including 58 open-weight entries). Offline, 24M \NameEn{} (8.38\% overall; 8.03\% on the seven public sets) places on the official Pareto frontier, outperforming 980M Canary-1B-v2 (8.43\%), 809M Whisper large-v3-turbo (8.75\%), 1.01B OWSM-CTC v4 1B (9.26\%), 97.0M asr4all-l (9.97\%), 254M TranscribePsy-250M (10.48\%), and 84M niagara-84m (10.90\%), while larger compact offline models such as 148M Kroko-ASR-XL-EN-Offline (6.59\%), 65M SpeedASR-v1-65M (7.38\%), and 289M Zipformer CR-CTC XL (8.07\%) score lower. Notably, on the blind \emph{Private (conversational)} split, our 24M offline model reaches 13.85\% WER---surpassing 24B Voxtral-Small-24B (15.46\%), 1.55B Whisper large-v3 (15.66\%), 980M Canary-1B-v2 (15.84\%), 809M Whisper large-v3-turbo (15.95\%), and 289M Zipformer CR-CTC XL (16.70\%). The 0.96\,s causal streaming mode reaches 9.41\% overall (9.00\% on the seven public sets, 14.99\% on \emph{Private (conversational)}), still outperforming 7.81B omniASR-LLM-7B-v2 (9.51\%), 8.0B VibeVoice-ASR (9.54\%), 4.43B Voxtral-Mini-4B-Realtime (9.72\%), and 97.0M asr4all-l (9.97\%).

\subsection{\Bench{}: Overall Streaming and Offline Accuracy}

Because the Open ASR track covers only English short-form audio and omits far-field meetings, broad accent diversity, code-switching, child and senior speech, and Chinese Mandarin, its scores alone do not capture real-world deployment robustness. \Bench{} includes its seven public sets as an Open ASR subset while expanding evaluation to 20 Chinese Mandarin components ($\approx$380.0\,h) and 27 English components ($\approx$865.6\,h) under one macro-averaged scoring protocol, exposing much wider performance gaps in noisy, far-field, and accented scenarios (\cref{tab:scenario}). All \Name{} accuracy results in this section are reported on FP32 ONNX weights with modified beam search (beam 4, blank penalty 0.6 for Chinese Mandarin and 0 for English); dynamic INT8 ONNX and 8-bit MNN exports are profiled for on-device efficiency in \cref{sec:efficiency}, with paired FP32 versus dynamic INT8 accuracy verified in \cref{tab:quant} (+0.12\,pp mean CER on 16 public Chinese Mandarin components and +0.17\,pp mean WER on all 7 public English Open ASR sets). Baseline parameter counts reflect deduplicated total parameters.

\begin{table}[t!]
  \centering
  \caption{\Bench{} streaming accuracy (macro error rate, \%) across 20 Chinese Mandarin and 27 English components, grouped by parameter tier (descending) and sorted by error rate within each tier. $^*$Baseline parameter estimates follow the benchmark snapshot; $^\S$model package size. Whole-utterance evaluations of streaming architectures (e.g., Nemotron) appear in \cref{app:effect-openvn}.}
  \label{tab:openvn-streaming-main}
  \footnotesize
  \renewcommand{\arraystretch}{0.90}
  \begin{tabular}{lllrrr}
    \toprule
    Language & Tier & Model & Params & Chunk & CER / WER $\downarrow$ \\
    \midrule
    \multirow{10}{*}{Chinese Mandarin CER}
      & \multirow{2}{*}{$>$300M}
        & Confucius4-R2T2 & 2.04B & 0.16\,s & 10.85 \\
      & & X2Streaming-ASR-4B-1009 & 4.43B & 0.08\,s & 14.27 \\
      \cmidrule(lr){2-6}
      & \multirow{2}{*}{35--300M}
        & X-ASR-zh-en & $\approx$154M$^*$ & 1.92\,s & 13.00 \\
      & & X-ASR-zh-en & $\approx$154M$^*$ & 0.96\,s & 14.44 \\
      \cmidrule(lr){2-6}
      & \multirow{5}{*}{$\le$35M}
        & Xiaomi Zipformer Small & 35M$^*$ & 1.28\,s & 16.39 \\
      & & Zipformer Small CTC (zh) & $\approx$23M$^*$ & 0.64\,s & 24.38 \\
      & & Zipformer-14M (zh) & 14M & 0.32\,s & 28.22 \\
      & & Moonshine streaming-tiny-zh & 27M & 0.50\,s & 32.85 \\
      & & Vosk small cn 0.22 & 66\,MB$^\S$ & 0.20\,s & 44.30 \\
      \cmidrule(lr){2-6}
      & \VNFocus{Ours}
        & \VNFocus{\NameZh{}} & \textbf{28M} & \textbf{0.96\,s} & \textbf{12.76} \\
    \midrule
    \multirow{14}{*}{English WER}
      & \multirow{2}{*}{$>$300M}
        & Confucius4-R2T2 & 2.04B & 0.16\,s & 11.32 \\
      & & X2Streaming-ASR-4B-1009 & 4.43B & 0.08\,s & 14.77 \\
      \cmidrule(lr){2-6}
      & \multirow{7}{*}{35--300M}
        & X-ASR-zh-en & $\approx$154M$^*$ & 1.92\,s & 12.89 \\
      & & X-ASR-zh-en & $\approx$154M$^*$ & 0.96\,s & 13.96 \\
      & & asr4all-l & 97.0M & 0.64\,s & 17.15 \\
      & & Moonshine streaming-medium & 266M & 0.50\,s & 18.98 \\
      & & asr4all-m & 55.8M & 0.64\,s & 19.26 \\
      & & Moonshine streaming-small & 140M & 0.50\,s & 20.85 \\
      & & Moonshine streaming-tiny & 44M & 0.50\,s & 29.12 \\
      \cmidrule(lr){2-6}
      & \multirow{4}{*}{$\le$35M}
        & Xiaomi Zipformer Small & 35M$^*$ & 1.28\,s & 22.59 \\
      & & asr4all-s & 28.2M & 0.64\,s & 22.76 \\
      & & Vosk small en-us 0.15 & 68\,MB$^\S$ & 0.20\,s & 38.43 \\
      & & Zipformer-20M (LibriSpeech) & 20M & 0.32\,s & 47.11 \\
      \cmidrule(lr){2-6}
      & \VNFocus{Ours}
        & \VNFocus{\NameEn{}} & \textbf{24M} & \textbf{0.96\,s} & \textbf{13.09} \\
    \bottomrule
  \end{tabular}
\end{table}

In \cref{tab:openvn-streaming-main}, at the matched 0.96\,s chunk size, our Chinese Mandarin and English models use roughly one-sixth of the listed X-ASR parameter count and score 12.76\% CER and 13.09\% WER on \Bench{}, 1.68 and 0.87 percentage points lower than the approximately 154M X-ASR. The 1.92\,s X-ASR configuration narrows the Chinese Mandarin gap to 0.24 points and gives X-ASR a 0.20-point lead on English. Among streaming models of 35M parameters or fewer, our models lead the runner-up by 3.63 points in Chinese Mandarin (Xiaomi 35M, 16.39\%) and 9.50 points in English (Xiaomi 35M, 22.59\%). Confucius4-R2T2 (2.04B) provides a larger streaming reference with re-encoding of the accumulated audio at each step.

\begin{table}[t!]
  \centering
  \caption{\Bench{} Chinese Mandarin offline accuracy (macro CER, \% across 20 components), grouped by parameter tier (descending) and sorted by CER within each tier. Covers 24 open-weight Chinese Mandarin offline models in \Bench{} (all 25 open-weight offline and whole-utterance configurations appear in \cref{app:effect-openvn}). $^*$Baseline parameter estimates follow the benchmark snapshot; $^\dagger$whole-utterance decoding on a streaming architecture; $^\parallel$plus 1.30B tokenizer; $^\ddagger$proprietary model (not open-sourced).}
  \label{tab:openvn-offline-main}
  \footnotesize
  \renewcommand{\arraystretch}{0.90}
  \begin{tabular}{llrr}
    \toprule
    Tier & Model & Params & CER $\downarrow$ \\
    \midrule
    \multirow{13}{*}{$>$300M}
      & FireRedASR2-AED & $\approx$1.1B$^*$ & 8.00 \\
      & FireRedASR2-LLM & 8.3B$^*$ & 8.03 \\
      & Qwen3-ASR-1.7B & 2.04B & 9.36 \\
      & Confucius4-R2T2 & 2.04B & 9.94 \\
      & MiMo-V2.5-ASR & 8.02B$^\parallel$ & 9.96 \\
      & Qwen3-ASR-0.6B & 780M & 10.50 \\
      & Fun-ASR-Nano-2512 & 830M & 10.86 \\
      & ARK-ASR-0.6B & 1.15B & 11.32 \\
      & Audio8-ASR-0.1B & 324M & 12.89 \\
      & OWSM-CTC v4 1B & 1.01B & 22.46 \\
      & omniASR-CTC-1B-v2 & 976M & 26.78 \\
      & Whisper large-v3-turbo & 809M & 30.91 \\
      & omniASR-CTC-300M-v2 & 326M & 33.13 \\
    \midrule
    \multirow{9}{*}{35--300M}
      & Paraformer-large & 220M$^*$ & 11.16 \\
      & SenseVoiceSmall & 234M$^*$ & 11.54 \\
      & auden-asr-zh-en & 176M & 11.82 \\
      & Paraformer & 71M & 13.64 \\
      & Dolphin base & 140M$^*$ & 17.52 \\
      & Moonshine base-zh & 61M & 26.75 \\
      & Whisper small & 244M & 34.49 \\
      & Whisper base & 74M & 60.71 \\
      & Whisper tiny & 39M & 95.56 \\
    \midrule
    \multirow{2}{*}{$\le$35M}
      & Moonshine streaming-tiny-zh & 27M & 30.92$^\dagger$ \\
      & Moonshine tiny-zh & 27M & 32.14 \\
    \midrule
    \multirow{2}{*}{\VNFocus{Ours}}
      & \VNFocus{VoxNexus-ASR-zh-72M-v1$^\ddagger$} & \textbf{72M} & \textbf{9.44} \\
      & \VNFocus{\NameZh{}} & \textbf{28M} & \textbf{11.35} \\
    \bottomrule
  \end{tabular}
\end{table}

\begin{table}[htb!]
  \centering
  \caption{\Bench{} English offline accuracy (macro WER, \% across 27 components), grouped by parameter tier (descending) and sorted by WER within each tier; all 63 English offline configurations appear in \cref{app:effect-openvn}. $^*$Baseline parameter estimates follow the benchmark snapshot; $^\ddagger$proprietary model (not open-sourced).}
  \label{tab:openvn-offline-en}
  \scriptsize
  \renewcommand{\arraystretch}{0.86}
  \begin{tabular}{llrr}
    \toprule
    Tier & Model & Params & WER $\downarrow$ \\
    \midrule
    \multirow{20}{*}{$>$300M}
      & Qwen3-ASR-1.7B & 2.04B & 9.63 \\
      & Cohere Transcribe (03-2026) & 2.07B & 9.98 \\
      & ARK-ASR-0.6B & 1.15B & 10.18 \\
      & granite-speech-5.0-470m-turboctc-nc & 473M & 10.28 \\
      & Qwen3-Omni-30B-A3B-Instruct & 30B (3B act.) & 10.44 \\
      & Hojo-ASR-V1 & 5.19B & 10.54 \\
      & Parakeet TDT 0.6B v3 & 627M & 10.55 \\
      & Confucius4-R2T2 & 2.04B & 10.58 \\
      & Parakeet TDT 0.6B v2 & 600M$^*$ & 10.59 \\
      & Qwen3-ASR-0.6B & 780M & 10.76 \\
      & MOSS-Transcribe-Diarize & 909M & 10.88 \\
      & granite-speech-5.0-470m-turboctc & 473M & 10.97 \\
      & Canary-Qwen-2.5B & 2.56B & 11.05 \\
      & Distil-Whisper large-v3.5 & 756M & 11.30 \\
      & Phonon-2 & 627M & 11.77 \\
      & Canary-1B-v2 & 980M & 12.55 \\
      & Whisper large-v3-turbo & 809M & 13.57 \\
      & Audio8-ASR-0.1B & 324M & 13.90 \\
      & OWSM-CTC v4 1B & 1.01B & 14.40 \\
      & omniASR-CTC-1B-v2 & 976M & 20.67 \\
    \midrule
    \multirow{21}{*}{35--300M}
      & Kroko-ASR-XL-EN-Offline & 148M & 10.52 \\
      & Zipformer CR-CTC Transducer XL 290M & 289M & 12.55 \\
      & Canary-180M-Flash & 182M & 12.72 \\
      & Parakeet TDT-CTC 110M & 114M & 13.15 \\
      & SenseVoiceSmall & 234M$^*$ & 14.19 \\
      & TranscribePsy-250M-EU-sub & 254M & 14.83 \\
      & auden-asr-zh-en & 176M & 15.17 \\
      & asr4all-l & 97.0M & 15.24 \\
      & Whisper small.en & 244M & 15.34 \\
      & Distil-Whisper small.en & 166M & 15.46 \\
      & Whisper small & 244M & 16.07 \\
      & niagara-84m & 84M$^*$ & 16.34 \\
      & asr4all-m & 55.8M & 17.37 \\
      & niagara-38m & 38M & 18.10 \\
      & Moonshine base & 61M & 18.18 \\
      & Whisper base.en & 74M & 20.55 \\
      & Whisper base & 74M & 21.46 \\
      & Whistle & 55M & 22.47 \\
      & Whisper tiny.en & 39M & 24.63 \\
      & Whisper tiny & 39M & 28.99 \\
      & Wav2Vec2-Base-960h & 94M & 38.67 \\
    \midrule
    \multirow{10}{*}{$\le$35M}
      & Conformer-CTC Medium & 30M & 17.59 \\
      & Conformer-CTC Small & 13M & 20.57 \\
      & niagara-19m & 19M & 20.69 \\
      & asr4all-s & 28.2M & 20.87 \\
      & Moonshine tiny & 27M & 23.00 \\
      & niagara-9m & 9M$^*$ & 24.71 \\
      & QuartzNet15x5 & 19M & 25.80 \\
      & Citrinet-256 & 10M & 46.52 \\
      & femto-asr & 2.4M & 59.59 \\
      & AuroraASR-1M & 0.95M & 61.11 \\
    \midrule
    \multirow{2}{*}{\VNFocus{Ours}}
      & \VNFocus{VoxNexus-ASR-en-65M-v1$^\ddagger$} & \textbf{65.3M} & \textbf{10.21} \\
      & \VNFocus{\NameEn{}} & \textbf{24M} & \textbf{11.81} \\
    \bottomrule
  \end{tabular}
\end{table}

\paragraph{Offline accuracy.} In offline mode, \NameZh{} and \NameEn{} reach 11.35\% Chinese Mandarin CER and 11.81\% English WER on \Bench{} (\cref{tab:openvn-offline-main,tab:openvn-offline-en}). The Chinese Mandarin model rivals 220M Paraformer-large (11.16\%) and outperforms 234M SenseVoiceSmall (11.54\%) and 176M auden-asr-zh-en (11.82\%). The English model outperforms 182M Canary-180M-Flash (12.72\%), 114M Parakeet TDT-CTC 110M (13.15\%), 980M Canary-1B-v2 (12.55\%), 289M Zipformer CR-CTC Transducer XL 290M (12.55\%), and 809M Whisper large-v3-turbo (13.57\%), while 148M Kroko-ASR-XL-EN-Offline (10.52\%) scores lower. \Cref{app:effect-openvn} lists all 38 Chinese Mandarin and 77 English configurations.

\paragraph{Rankings do not transfer.} A central finding of \Bench{} is that strong scores on the Open ASR track do not reliably predict broad-domain robustness. On the official nine-set Open ASR track (\cref{tab:openasr-cmp}), 289M Zipformer CR-CTC XL (8.07\%) and 618M Nemotron Speech Streaming (7.47\%) both outperform offline \NameEn{} (8.38\%, while 980M Canary-1B-v2 already trails at 8.43\% once the two private sets are included). Under \Bench{}'s unified scoring protocol---where \NameEn{} scores 8.25\% offline and 9.18\% streaming on the seven-set Open ASR group (versus 8.03\% / 9.00\% in \cref{tab:openasr}, because Earnings-22 is decoded as full calls with compound-word merging)---four 0.18B--1B systems beat our 24M offline model on that seven-set subset: whole-utterance Nemotron Speech Streaming 0.6B (7.03\%), Zipformer CR-CTC XL 290M (7.61\%), Canary-180M-Flash (7.95\%), and Canary-1B-v2 (8.08\%). Across all 27 \Bench{} English components, however, all four fall behind 24M \NameEn{} (11.81\% vs.\ 11.98\%, 12.55\%, 12.72\%, and 12.55\%).

\paragraph{Test-set overlap audit.} The Open ASR Leaderboard was not used for any tuning and serves as an external check for English. We audited overlap between our English fine-tuning corpus and all seven Open ASR Leaderboard test sets (69,884 utterances, 154.57\,h) across recording/session IDs, exact normalized transcripts, and 10-word interior spans. Recording-ID matching found zero overlaps; 10-word span matching identified 11 overlapping source recordings in GigaSpeech-Cleaned (1,313 utterances) and 73 additional span matches across GigaSpeech, SPGISpeech, URGENT 2024, and Monsoon (1,313 + 73 = 1,386 utterances / 2.29\,h in total, or 1,517 utterances / 2.38\,h when also excluding all $\ge$5-word boilerplate matches). Recomputing WER on a pre-release checkpoint of the same recipe with the pinned Open ASR scorer after removing all 1,386 utterances shifts the seven-set average by only +0.03 points offline and +0.04 points in streaming mode, leaving the headline results unchanged. A matching audit of our Chinese Mandarin fine-tuning corpus against all 56 \Bench{} Chinese Mandarin units found zero recording-ID or test-split path overlaps, with $\ge$12-character text matches consisting only of shared corpus prompt headers read by different speakers.

\subsection{Where the Gains Are: Results by Scenario}

\begin{table}[htb!]
  \centering
  \caption{\Bench{} error rates (\%) by scenario group across representative streaming and offline models (top: Chinese Mandarin CER across 20 components; bottom: English WER across 27 components; baselines sorted by \emph{Conv.} error within each mode, followed by our highlighted models; complete per-scenario results for all $\le$300M models appear in \cref{tab:scenario-app-zh,tab:scenario-app-en}). Columns: \textbf{Read} = clean read speech; \textbf{Conv.} = noisy, far-field, and spontaneous multi-speaker conversation (WenetSpeech TEST\_NET and TEST\_MEETING, MagicData-RAMC, AliMeeting near/far, AISHELL-4/5, AMI IHM/SDM, CHiME-6, MMCSG, AppTek, EdAcc, Rev16); \textbf{Accent} = regional and non-native accents; \textbf{Domain} = domain-specific speech; \textbf{CS} = Chinese Mandarin--English code-switching; \textbf{Child/Sen.} = child and senior speech; \textbf{AMI-SDM} = far-field single distant microphone meeting room (within English \emph{Conv.}); \textbf{MMCSG-far} = far-field smart-glasses conversation partner (within English \emph{Conv.}); \textbf{Macro} = unweighted macro average across all components. Bold marks the lowest error rate on \emph{Conv.}, \emph{AMI-SDM}, and \emph{MMCSG-far} within each mode. $^*$Baseline parameter estimate; $^\dagger$whole-utterance decoding on a streaming architecture (grouped with offline models); $^\ddagger$proprietary model (not open-sourced).}
  \label{tab:scenario}
  \footnotesize
  \renewcommand{\arraystretch}{0.82}
  \setlength{\tabcolsep}{4.5pt}
  \resizebox{\linewidth}{!}{%
  \begin{tabular}{@{}llrrrrrrr@{}}
    \toprule
    \multicolumn{9}{@{}l}{\textbf{Chinese Mandarin (CER, \%)}} \\
    \cmidrule(lr){1-9}
    Model (mode) & Params & Read & Conv. & Accent & Domain & CS & Child/Sen. & Macro \\
    \midrule
    Confucius4-R2T2 (stream 0.16\,s) & 2.04B & 3.34 & \textbf{15.48} & 9.12 & 4.66 & 9.26 & 12.29 & 10.85 \\
    X2Streaming-ASR (stream 0.08\,s) & 4.43B & 4.44 & 18.32 & 13.17 & 7.38 & 12.80 & 19.72 & 14.27 \\
    X-ASR-zh-en (stream 0.96\,s) & 154M$^*$ & 4.79 & 19.43 & 16.31 & 6.37 & 10.97 & 19.03 & 14.44 \\
    Xiaomi Zipformer Small (stream 1.28\,s) & 35M$^*$ & 7.29 & 21.97 & 14.54 & 9.05 & 12.36 & 20.16 & 16.39 \\
    \VNFocus{\NameZh{} (stream 0.96\,s)} & \textbf{28M} & 6.32 & 17.01 & 10.73 & 7.33 & 9.75 & 15.20 & 12.76 \\
    \cmidrule(lr){1-9}
    FireRedASR2-AED (offline) & $\approx$1.1B$^*$ & 1.82 & \textbf{11.11} & 7.49 & 3.75 & 6.93 & 9.95 & 8.00 \\
    Qwen3-ASR-1.7B (offline) & 2.04B & 2.38 & 13.85 & 8.01 & 3.75 & 7.51 & 10.41 & 9.36 \\
    MiMo-V2.5-ASR (offline) & 8.02B & 1.35 & 14.81 & 8.64 & 3.67 & 7.45 & 12.77 & 9.96 \\
    Qwen3-ASR-0.6B (offline) & 780M & 3.04 & 14.98 & 8.82 & 4.55 & 9.00 & 12.05 & 10.50 \\
    Paraformer-large (offline) & 220M$^*$ & 3.66 & 15.86 & 9.36 & 4.54 & 9.59 & 12.72 & 11.16 \\
    Fun-ASR-Nano-2512 (offline) & 830M & 2.69 & 15.88 & 8.70 & 4.54 & 8.47 & 12.94 & 10.86 \\
    ARK-ASR-0.6B (offline) & 1.15B & 3.12 & 16.48 & 9.89 & 4.48 & 8.22 & 13.88 & 11.32 \\
    OWSM-CTC v4 1B (offline) & 1.01B & 7.57 & 28.04 & 22.21 & 13.82 & 22.45 & 28.34 & 22.46 \\
    Nemotron 3.5 Streaming 0.6B (stream 0.32\,s$^\dagger$) & 638M & 17.58 & 29.86 & 23.55 & 16.16 & 28.75 & 37.12 & 27.26 \\
    Whisper large-v3-turbo (offline) & 809M & 6.13 & 35.90 & 25.82 & 10.77 & 42.47 & 45.97 & 30.91 \\
    \VNFocus{VoxNexus-ASR-zh-72M-v1$^\ddagger$ (offline)} & \textbf{72M} & 3.41 & 12.95 & 8.30 & 4.39 & 7.75 & 11.57 & 9.44 \\
    \VNFocus{\NameZh{} (offline)} & \textbf{28M} & 5.42 & 15.16 & 9.81 & 6.37 & 8.79 & 13.53 & 11.35 \\
    \midrule
    \multicolumn{9}{@{}l}{\textbf{English (WER, \%)}} \\
    \cmidrule(lr){1-9}
    Model (mode) & Params & Read & Conv. & Accent & Domain & AMI-SDM & MMCSG-far & Macro \\
    \midrule
    Confucius4-R2T2 (stream 0.16\,s) & 2.04B & 3.49 & \textbf{16.32} & 14.18 & 10.54 & \textbf{30.29} & 24.06 & 11.32 \\
    X-ASR-zh-en (stream 0.96\,s) & 154M$^*$ & 5.69 & 18.36 & 18.31 & 13.88 & 34.04 & 22.72 & 13.96 \\
    X2Streaming-ASR (stream 0.08\,s) & 4.43B & 5.92 & 21.28 & 17.58 & 12.85 & 41.31 & 29.37 & 14.77 \\
    Moonshine streaming-medium (stream 0.5\,s) & 266M & 6.56 & 26.84 & 25.50 & 16.64 & 44.85 & 45.83 & 18.98 \\
    Xiaomi Zipformer Small (stream 1.28\,s) & 35M$^*$ & 12.44 & 27.22 & 29.94 & 24.54 & 43.62 & 37.32 & 22.59 \\
    \VNFocus{\NameEn{} (stream 0.96\,s)} & \textbf{24M} & 6.76 & 17.75 & 16.48 & 11.13 & 32.87 & \textbf{22.02} & 13.09 \\
    \cmidrule(lr){1-9}
    Qwen3-ASR-1.7B (offline) & 2.04B & 2.36 & \textbf{14.47} & 11.80 & 9.05 & 27.99 & 21.71 & 9.63 \\
    Cohere Transcribe (offline) & 2.07B & 2.71 & 14.58 & 12.89 & 9.16 & \textbf{20.61} & 23.42 & 9.98 \\
    Qwen3-ASR-0.6B (offline) & 780M & 3.17 & 15.46 & 13.59 & 10.21 & 29.64 & 20.95 & 10.76 \\
    Qwen3-Omni-30B-A3B (offline) & 30B (3B act.) & 1.99 & 16.23 & 13.91 & 8.60 & 35.04 & 18.23 & 10.44 \\
    MOSS-Transcribe-Diarize (offline) & 909M & 3.48 & 16.98 & 12.50 & 9.91 & 35.32 & 21.83 & 10.88 \\
    Canary-Qwen-2.5B (offline) & 2.56B & 2.39 & 17.17 & 13.31 & 10.55 & 30.60 & 31.91 & 11.05 \\
    Distil-Whisper large-v3.5 (offline) & 756M & 3.60 & 17.60 & 12.79 & 9.78 & 32.67 & 22.03 & 11.30 \\
    Nemotron Speech Streaming (stream 1.12\,s$^\dagger$) & 618M & 4.03 & 18.10 & 15.25 & 10.27 & 29.79 & 37.88 & 11.98 \\
    Canary-1B-v2 (offline) & 980M & 2.89 & 19.32 & 15.15 & 10.85 & 35.74 & 22.82 & 12.55 \\
    Whisper large-v3-turbo (offline) & 809M & 2.99 & 21.42 & 14.33 & 13.23 & 34.37 & 43.10 & 13.57 \\
    Nemotron 3.5 Streaming 0.6B (stream 0.32\,s$^\dagger$) & 638M & 5.83 & 22.09 & 19.85 & 13.47 & 37.72 & 36.46 & 15.59 \\
    OWSM-CTC v4 1B (offline) & 1.01B & 4.09 & 22.24 & 16.95 & 13.25 & 37.31 & 41.22 & 14.40 \\
    \VNFocus{VoxNexus-ASR-en-65M-v1$^\ddagger$ (offline)} & \textbf{65.3M} & 4.09 & 15.03 & 11.71 & 9.65 & 28.30 & \textbf{17.75} & 10.21 \\
    \VNFocus{\NameEn{} (offline)} & \textbf{24M} & 5.74 & 16.21 & 14.27 & 10.69 & 30.50 & 19.77 & 11.81 \\
    \bottomrule
  \end{tabular}}
\end{table}

Across both languages, our compact models exhibit substantially stronger relative robustness in noisy, far-field, and spontaneous settings (\emph{Conv.}) than clean read speech alone suggests (\cref{tab:scenario}; complete per-scenario results for all $\le$300M models appear in \cref{tab:scenario-app-zh,tab:scenario-app-en}).

\paragraph{Streaming.} At 0.96\,s chunks, sub-30M \NameZh{} (17.01\% \emph{Conv.}) and \NameEn{} (17.75\% \emph{Conv.}) trail only 2.04B Confucius4-R2T2 (15.48\% / 16.32\%) while outperforming 4.43B X2Streaming-ASR (18.32\% / 21.28\%), 154M X-ASR (19.43\% / 18.36\%), 266M Moonshine streaming-medium (26.84\%), and 35M Xiaomi (21.97\% / 27.22\%). On English far-field \emph{MMCSG-far}, streaming \NameEn{} (22.02\%) leads every listed streaming baseline, including 2.04B Confucius4-R2T2 (24.06\%).

\paragraph{Offline and far-field.} While top billion-scale models (FireRedASR2-AED, Qwen3-ASR-1.7B, Cohere Transcribe) retain the lowest overall error rates, our compact models narrow the gap sharply outside clean read speech and overtake many far larger offline and whole-utterance systems on \emph{Conv.}: 28M \NameZh{} (15.16\%) beats 220M Paraformer-large (15.86\%), 830M Fun-ASR-Nano-2512 (15.88\%), 1.15B ARK-ASR-0.6B (16.48\%), and 809M Whisper large-v3-turbo (35.90\%), while proprietary 72M VoxNexus-ASR-zh-72M-v1 reaches 12.95\% (trailing only FireRedASR2-AED at 11.11\% among listed baselines and beating 2.04B Qwen3-ASR-1.7B and 8.02B MiMo-V2.5-ASR). On English \emph{Conv.}, 24M \NameEn{} (16.21\%) edges past 30B Qwen3-Omni-30B-A3B (16.23\%) and beats 2.56B Canary-Qwen-2.5B (17.17\%), whole-utterance 618M Nemotron Speech Streaming (18.10\%), 980M Canary-1B-v2 (19.32\%), and 809M Whisper large-v3-turbo (21.42\%). On \emph{MMCSG-far}, both 24M \NameEn{} (19.77\%) and proprietary 65.3M VoxNexus-ASR-en-65M-v1 (17.75\%, lowest among all listed offline baselines) surpass 2.04B Qwen3-ASR-1.7B (21.71\%) and 2.07B Cohere Transcribe (23.42\%).

\subsection{Where Do the Gains Come From?}

Because we keep the Zipformer architecture unchanged, three lines of evidence already visible in our tables point to data curation and training recipe---not architecture---as the primary drivers of accuracy: (1)~\emph{Same-family baselines:} public Zipformer streaming models at 14M--35M parameters (Zipformer-14M zh 28.22\%, Zipformer-20M en 47.11\%, Zipformer-CTC-23M 24.38\%, and Xiaomi Zipformer Small 16.39\% / 22.59\%) trail our 28M/24M streaming models by 3.63--34.02 points, and even 289M offline Zipformer CR-CTC XL (12.55\%) trails our 24M offline model (11.81\%) on English \Bench{}. (2)~\emph{Scenario fingerprint:} our margins concentrate on conversation, accents, code-switching, and child/senior speech rather than clean read speech, consistent with broad multi-scenario data coverage rather than parameter capacity being the main lever. (3)~\emph{Recipe scalability:} applying the same recipe at 65M--72M lowers offline error further to 9.44\% Chinese Mandarin CER and 10.21\% English WER, while serving both modes from one set of weights carries a bounded cost of 1.28--1.41 points on \Bench{}.

\subsection{One Set of Weights, Two Modes}

A single set of weights serves both offline and 0.96\,s streaming decoding at a cost of roughly one point: switching from offline to 0.96\,s streaming adds 1.41 points on \Bench{} Chinese Mandarin (11.35 $\rightarrow$ 12.76), 1.28 points on \Bench{} English (11.81 $\rightarrow$ 13.09), and 1.03 points on the official nine-set Open ASR Leaderboard (8.38 $\rightarrow$ 9.41; 0.97 points on the seven public sets, 8.03 $\rightarrow$ 9.00).

\Cref{tab:chunk} shows the trade-off between chunk length and accuracy. At the default 3.84\,s left context, each halving of the chunk costs 0.67--0.79 points in Chinese Mandarin and 0.50--0.66 points in English. Left context matters less: extending it from 3.84\,s to 10.24\,s gains at most 0.24 points. All released streaming packages and Chinese Mandarin phone runs in \cref{sec:efficiency} use the default 0.96\,s chunk; the proprietary English phone build uses 0.32\,s (13.96\% in \cref{tab:chunk}) for sub-second first-word response.

\begin{table}[htb!]
  \centering
  \caption{\Bench{} macro error rates (\%) by streaming chunk length and left context (FP32 ONNX across the 20 public Chinese Mandarin and 27 public English components; evaluated on a pre-release same-architecture checkpoint to isolate chunk and left-context scaling). Bold: default block and left context. $^\ddagger$Chunk used by the proprietary English phone build in \cref{sec:efficiency}.}
  \label{tab:chunk}
  \small
  \begin{tabular}{lrrrrrrrr}
    \toprule
     & \multicolumn{4}{c}{Chinese Mandarin, left context} & \multicolumn{4}{c}{English, left context} \\
    \cmidrule(lr){2-5}\cmidrule(lr){6-9}
    Chunk & 2.56\,s & 3.84\,s & 5.12\,s & 10.24\,s & 2.56\,s & 3.84\,s & 5.12\,s & 10.24\,s \\
    \midrule
    0.32\,s & 14.00 & 13.89 & 13.86 & 13.83 & 14.15 & 13.96$^\ddagger$ & 13.86 & 13.72 \\
    0.48\,s & 13.51 & 13.38 & 13.35 & 13.33 & 13.73 & 13.57 & 13.49 & 13.38 \\
    0.64\,s & 13.18 & 13.10 & 13.07 & 13.05 & 13.47 & 13.30 & 13.22 & 13.12 \\
    0.96\,s & 12.78 & \textbf{12.71} & 12.68 & 12.66 & 13.14 & \textbf{13.01} & 12.93 & 12.84 \\
    1.28\,s & 12.49 & 12.43 & 12.41 & 12.39 & 12.91 & 12.80 & 12.72 & 12.65 \\
    \midrule
    Offline & \multicolumn{4}{c}{11.35} & \multicolumn{4}{c}{11.74} \\
    \bottomrule
  \end{tabular}
\end{table}

\paragraph{Quantization impact (FP32 vs.\ dynamic INT8).}
Because the example scripts and mobile deployments in \cref{sec:efficiency} use quantized exports rather than FP32, we evaluate the released 0.96\,s streaming ONNX exports comparing FP32 against dynamic INT8 (shrinking the ONNX footprint 3.5$\times$, from 99.6 to 28.3\,MiB in Chinese Mandarin and from 90.8 to 26.0\,MiB in English) under the same \Bench{} scoring protocol (\cref{tab:quant}). For \NameZh{} (paired on CPU across 16 public components spanning all six scenario groups), dynamic INT8 increases macro CER by only \textbf{+0.12\,pp} (11.48\% $\rightarrow$ 11.60\%, per-component range $-0.17$ to $+0.27$\,pp). For \NameEn{} (evaluated on CPU against the FP32 GPU reference across all 7 public Open ASR sets, 69,556 scored utterances / 154.6\,h), dynamic INT8 increases macro WER by \textbf{+0.17\,pp} (9.18\% $\rightarrow$ 9.35\%, per-set range $+0.05$ to $+0.36$\,pp), confirming that on-device quantization preserves nearly all FP32 accuracy in both languages.

\begin{table}[htb!]
  \centering
  \caption{FP32 vs.\ dynamic INT8 streaming accuracy (0.96\,s chunk, modified beam search with beam 4) of the released ONNX exports. Top: \NameZh{} paired on CPU (blank penalty 0.6) on representative public \Bench{} components across all six scenario groups plus the 16-component macro average. Bottom: \NameEn{} dynamic INT8 on CPU vs.\ the FP32 GPU reference (blank penalty 0) across all seven public \Bench{} Open ASR sets (69,556 scored utterances, 154.6\,h; the 9.18\% FP32 average differs from 9.00\% in \cref{tab:openasr} due to \Bench{}'s unified scoring protocol, which decodes Earnings-22 as full calls and uses its pinned September 2025 normalizer).}
  \label{tab:quant}
  \footnotesize
  \renewcommand{\arraystretch}{0.90}
  \begin{tabular}{llrrr}
    \toprule
    Language / Group & Component & FP32 & Dynamic INT8 & $\Delta$ (pp) \\
    \midrule
    \multicolumn{5}{l}{\emph{\NameZh{} (Chinese Mandarin CER, \%, 99.6\,MiB FP32 $\rightarrow$ 28.3\,MiB INT8)}} \\
    Read & AISHELL-1 & 4.39 & 4.49 & +0.10 \\
    Conversation & WenetSpeech TEST\_NET & 8.55 & 8.74 & +0.19 \\
    Conversation & AISHELL-4 & 18.69 & 18.84 & +0.15 \\
    Conversation (far) & AliMeeting far & 29.56 & 29.55 & $-$0.01 \\
    Accent & Mandarin Heavy Accent & 10.73 & 10.94 & +0.21 \\
    Domain-specific & SpeechIO (26 subsets) & 6.50 & 6.72 & +0.22 \\
    Code-switching & TALCS & 7.91 & 8.05 & +0.14 \\
    Child \& senior & ChildTalk & 17.99 & 18.16 & +0.17 \\
    \textbf{16-component macro avg.} & \textbf{All six scenario groups} & \textbf{11.48} & \textbf{11.60} & \textbf{+0.12} \\
    \midrule
    \multicolumn{5}{l}{\emph{\NameEn{} (English WER, \%, 90.8\,MiB FP32 $\rightarrow$ 26.0\,MiB INT8)}} \\
    Open ASR & AMI-Cleaned & 11.65 & 11.82 & +0.17 \\
    Open ASR & Earnings22-Cleaned-AA & 12.32 & 12.66 & +0.34 \\
    Open ASR & GigaSpeech-Cleaned & 9.34 & 9.42 & +0.08 \\
    Open ASR & SPGISpeech & 4.04 & 4.09 & +0.05 \\
    Open ASR & Voice Arena Monsoon en-IN & 6.20 & 6.33 & +0.13 \\
    Open ASR & VoxPopuli-Cleaned-AA & 3.89 & 3.98 & +0.09 \\
    Open ASR & URGENT 2024 noisy & 16.82 & 17.18 & +0.36 \\
    \textbf{7-set macro avg.} & \textbf{All Open ASR sets} & \textbf{9.18} & \textbf{9.35} & \textbf{+0.17} \\
    \bottomrule
  \end{tabular}
\end{table}

\section{Efficiency on Real Phones}
\label{sec:efficiency}

Released quantized exports run faster than real time on every tested phone with open-source runtimes, while the VoxNexus-proprietary engine adds a further 2--6$\times$ speedup and sub-second English first-word latency. We profile on-device throughput, initialization latency, and peak memory across six retail phones: iPhone 16 Pro (iOS arm64), four 64-bit Android phones (Galaxy S25 Ultra, Pixel 8, TECNO CAMON 40 Pro, Moto G05), and a 2\,GB, 32-bit Android Go entry phone (TECNO POP 7). We evaluate our released quantized packages on open-source CPU runtimes (\texttt{VoxNexus-sherpa-mnn}, stock MNN 3.6.2, \texttt{asr-inference} v0.4.2, and stock \texttt{sherpa-onnx} v2.0.2 with 2--4 threads) alongside 8-bit builds on the VoxNexus-proprietary engine.

\subsection{Protocol and metrics}

Chinese Mandarin tests use AISHELL-100 (100 utterances from the AISHELL-1 test split, fed in 60\,ms audio steps): all streaming runtimes of \NameZh{} decode the released 0.96\,s chunks, while open baselines use their native chunks (CTC 0.64\,s, Xiaomi 1.28\,s, X-ASR 0.96\,s). English tests evaluate the released 0.96\,s INT8 ONNX export on stock \texttt{sherpa-onnx} over a 40-utterance multi-domain set across all six phones, and compare the 0.32\,s proprietary streaming build against Cactus Whistle v4.1.4 and six open baselines on a 7.744\,s, 18-word utterance (30\,ms leading silence).

Real-time factor (RTF) is inference compute time divided by audio duration ($<1.0$ is faster than real time). Engine initialization time (\textbf{Init}) is measured in a fresh process (warm OS page cache, excluding OS process spawn) from invoking the recognizer constructor to readiness for audio: the proprietary engine and Whistle use memory-mapped weights, whereas MNN and \texttt{sherpa-onnx} (\texttt{ORT\_ENABLE\_ALL}) deserialize weights and construct or optimize execution graphs during initialization. Peak memory is reported as iOS \texttt{phys\_footprint} and Android proportional set size (PSS). Multi-utterance runs enforce a 150--240\,s cumulative decode time cap per model to prevent thermal shutdown on budget devices; runs reaching this cap stop cleanly without crashes or OOM (completed counts shown in parentheses), and because AISHELL-100 is ordered by ascending duration (2.3--10.1\,s), truncated prefixes slightly increase rather than understate slow-baseline RTF due to fixed per-utterance tail-flush or 30\,s window overhead.

\subsection{Chinese Mandarin phones: same-model runtime comparison}

\begin{table}[htbp]
  \centering
  \caption{Chinese Mandarin phone RTF on AISHELL-100 (100 utterances). Parentheses give completed utterances when fewer than 100 (stopped at the per-model cumulative decode time cap). The first four rows of each mode run \NameZh{} across open-source and proprietary runtimes.}
  \label{tab:phone-zh-rtf}
  \small
  \resizebox{\linewidth}{!}{%
  \begin{tabular}{llrrrrrr}
    \toprule
    System & Mode & iPhone & S25 & Pixel 8 & CAMON & Moto & POP 7 \\
    \midrule
    \VNFocus{\NameZh{}, proprietary (0.96\,s)} & Stream & \textbf{0.0067} & \textbf{0.0054} & \textbf{0.0092} & \textbf{0.0133} & \textbf{0.0576} & \textbf{0.0986} \\
    \VNFocus{\NameZh{}, VoxNexus-sherpa-mnn (0.96\,s)} & Stream & 0.0126 & 0.0138 & 0.0251 & 0.0399 & 0.1311 & 0.3888 \\
    \VNFocus{\NameZh{}, MNN 3.6.2 (0.96\,s)} & Stream & 0.0172 & 0.0219 & 0.0601 & 0.0710 & 0.2107 & 0.6231 (86) \\
    \VNFocus{\NameZh{}, sherpa-onnx (0.96\,s, INT8)} & Stream & 0.0239 & 0.0327 & 0.1084 & 0.0626 & 0.1925 & 0.5906 (63) \\
    Zipformer Small CTC (zh) & Stream & 0.0137 & 0.0161 & 0.0321 & 0.0404 & 0.1326 & 0.3525 (92) \\
    Xiaomi Zipformer Small & Stream & 0.0305 & 0.0431 & 0.1483 & 0.0831 & 0.2573 & 0.6946 (56) \\
    X-ASR-zh-en & Stream & 0.0456 & 0.0706 & 0.3267 & 0.1056 & 0.3629 (90) & 1.0380 (40) \\
    \midrule
    \VNFocus{\NameZh{}, proprietary} & Offline & \textbf{0.0061} & \textbf{0.0052} & \textbf{0.0086} & \textbf{0.0124} & \textbf{0.0564} & \textbf{0.0938} \\
    \VNFocus{\NameZh{}, asr-inference (MNN)} & Offline & 0.0075 & 0.0179 & 0.0247 & 0.0292 & 0.1073 & 0.3466 \\
    \VNFocus{\NameZh{}, VoxNexus-sherpa-mnn} & Offline & 0.0131 & 0.0141 & 0.0324 & 0.0382 & 0.1375 & 0.3856 \\
    \VNFocus{\NameZh{}, MNN 3.6.2} & Offline & 0.0182 & 0.0263 & 0.0633 & 0.0707 & 0.2097 & 0.6268 (85) \\
    Paraformer & Offline & 0.0080 & 0.0062 & 0.0097 & 0.0137 & 0.0603 & 0.1711 \\
    Moonshine Base-zh v2~\cite{jeffries2024moonshine,king2025flavors} & Offline & 0.0229 & 0.0210 & 0.0434 & 0.0605 & 0.2065 & 0.4365 (79) \\
    Dolphin Base CTC~\cite{meng2025dolphin} & Offline & 0.0277 & 0.0204 & 0.0364 & 0.0380 & 0.2100 & 0.4128 (82) \\
    auden-asr-zh-en & Offline & 0.0200 & 0.0187 & 0.0316 & 0.0449 & 0.1749 & 0.4404 (79) \\
    Paraformer-large & Offline & 0.0249 & 0.0168 & 0.0287 & 0.0483 & 0.2144 & 0.7627 (52) \\
    SenseVoiceSmall & Offline & 0.0244 & 0.0166 & 0.0260 & 0.0372 & 0.2111 & 0.8611 (47) \\
    Whisper small & Offline & 0.3649 & 0.2719 & 0.4728 (95) & 0.5594 (84) & 2.2135 (21) & 7.6618 (8) \\
    \bottomrule
  \end{tabular}}
\end{table}

\begin{figure}[htbp]
  \centering
  \includegraphics[width=0.92\linewidth]{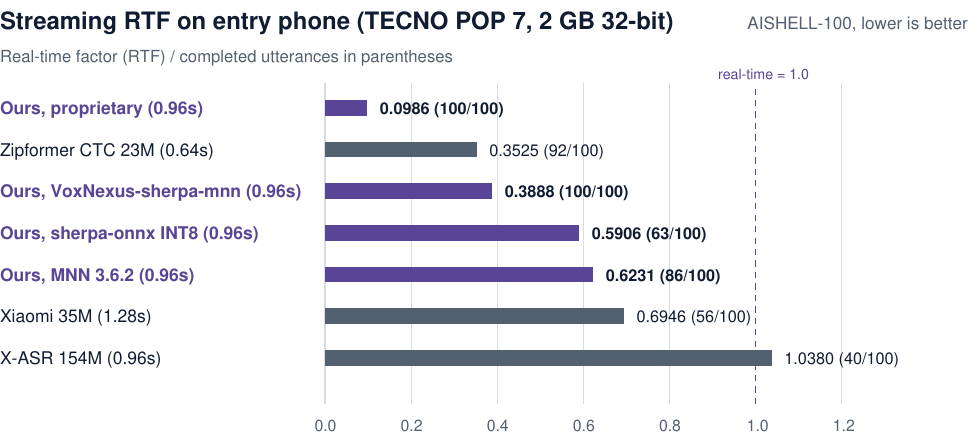}
  \caption{Chinese Mandarin 0.96\,s streaming RTF of \NameZh{} across four runtimes (purple) versus open streaming baselines on \texttt{sherpa-onnx} (gray) on the entry-level TECNO POP 7 (2\,GB, 32-bit, AISHELL-100). Completed utterance counts appear in parentheses.}
  \label{fig:phone-rtf}
\end{figure}

\Cref{tab:phone-zh-rtf} compares \NameZh{} across our open-source MNN runtime \texttt{VoxNexus-sherpa-mnn}\footnote{\url{https://github.com/VoxNexusAI/VoxNexus-sherpa-mnn}}, stock MNN 3.6.2, \texttt{asr-inference}, stock \texttt{sherpa-onnx} v2.0.2 (ONNX Runtime 1.28.2), and the VoxNexus-proprietary engine against ten open baselines on \texttt{sherpa-onnx}. On open-source runtimes, our released 8-bit MNN package on \texttt{VoxNexus-sherpa-mnn} completes all 100 utterances on every phone at 0.0126--0.3888 streaming RTF, and our released 0.96\,s INT8 ONNX export on stock \texttt{sherpa-onnx} runs at 0.0239--0.5906 RTF---outpacing Xiaomi 35M (0.0305--0.6946) and X-ASR 154M (0.0456--1.0380) on their completed utterances on the same runtime. With the VoxNexus-proprietary engine, \NameZh{} reaches 0.0054--0.0986 streaming RTF (1.9--3.9$\times$ faster than \texttt{VoxNexus-sherpa-mnn} and 2.6--6.5$\times$ faster than MNN 3.6.2) and 0.0052--0.0938 offline (\cref{fig:phone-rtf}). Compared against offline 234M SenseVoiceSmall (240.0\,MB INT8 package on \texttt{sherpa-onnx}: 0.0166--0.8611 RTF with only 47/100 utterances completed on POP 7, 353.6\,ms--12.8\,s initialization, and 328.7--450.2\,MiB peak memory), our open-source \texttt{VoxNexus-sherpa-mnn} export completes all 100 utterances on POP 7 at 2.2$\times$ lower RTF (0.3856 vs.\ 0.8611), 17.7$\times$ faster initialization (720.6\,ms vs.\ 12.8\,s), and 3.8$\times$ lower peak memory (85.8 vs.\ 328.7\,MiB), while the VoxNexus-proprietary engine runs 3.0--9.2$\times$ faster in offline RTF (2.8--8.7$\times$ faster even in 0.96\,s streaming mode) with 3.1--21$\times$ lower peak memory (16.0--144.9\,MiB) and 2.4--11.5\,ms initialization.

\begin{table}[htbp]
  \centering
  \caption{\NameZh{} streaming latency and memory at 0.96\,s chunk (960\,ms real-time budget) with the VoxNexus-proprietary engine across all six phones, contrasted with open-source \texttt{VoxNexus-sherpa-mnn} and stock \texttt{sherpa-onnx} (INT8) on the entry-level POP 7. Columns: \textbf{Init} = in-process engine initialization time; \textbf{Peak} = peak memory (iOS \texttt{phys\_footprint} / Android PSS); \textbf{Chunk P50/P95} = per-chunk compute latency; \textbf{Budget (P95)} = P95 chunk compute divided by 960\,ms; \textbf{Finalize} = P50/P95 tail latency after speech ends.}
  \label{tab:phone-zh-resources}
  \small
  \setlength{\tabcolsep}{4.5pt}
  \begin{tabular}{lrrrrr}
    \toprule
    Device (runtime) & Init (ms) & Peak (MiB) & Chunk P50/P95 (ms) & Budget (P95) & Finalize (ms) \\
    \midrule
    \VNFocus{iPhone 16 Pro (proprietary)} & \textbf{2.4} & \textbf{16.0} & \textbf{5.8 / 6.1} & \textbf{0.6\%} & 6.0 / 11.6 \\
    \VNFocus{S25 Ultra (proprietary)} & \textbf{11.5} & 97.3 & \textbf{4.6 / 4.8} & \textbf{0.5\%} & 4.9 / 9.3 \\
    \VNFocus{Pixel 8 (proprietary)} & \textbf{9.8} & 103.0 & \textbf{7.5 / 10.4} & \textbf{1.1\%} & 7.9 / 15.5 \\
    \VNFocus{CAMON 40 Pro (proprietary)} & \textbf{2.8} & 144.9 & \textbf{9.8 / 19.7} & \textbf{2.1\%} & 10.1 / 20.2 \\
    \VNFocus{Moto G05 (proprietary)} & \textbf{4.6} & 85.9 & \textbf{49.1 / 58.2} & \textbf{6.1\%} & 50.9 / 101.4 \\
    \VNFocus{POP 7 (proprietary)} & \textbf{11.5} & \textbf{55.2} & \textbf{81.9 / 92.1} & \textbf{9.6\%} & 96.6 / 180.6 \\
    \midrule
    POP 7 (VoxNexus-sherpa-mnn, 0.96\,s) & 720.6 & 85.8 & 341.1 / 440.2 & 45.9\% & 293.5 / 550.6 \\
    POP 7 (sherpa-onnx, 0.96\,s INT8) & 23,208.4 & 107.5 & 457.1 / 484.6 & 50.5\% & 889.1 / 958.0 \\
    \bottomrule
  \end{tabular}
\end{table}

On the POP 7 (\cref{tab:phone-zh-resources}), the released 8-bit MNN package on \texttt{VoxNexus-sherpa-mnn} initializes in 720.6\,ms (versus 23.2\,s for \texttt{sherpa-onnx} INT8 graph optimization and weight prepacking) and uses 45.9\% of the 960\,ms chunk budget at P95 (440.2\,ms) within 85.8\,MiB PSS; the proprietary build (27.6\,MB package) further reduces initialization to 11.5\,ms, peak PSS to 55.2\,MiB, and P95 chunk compute to 92.1\,ms (9.6\% budget).

\subsection{English phones: causal streaming and Cactus Whistle}

We compare \NameEn{} against Cactus Whistle v4.1.4\footnote{\url{https://huggingface.co/Cactus-Compute/whistle}} (55.2M total / 36.3M active parameters, 16.92\,MB CQ-W2A8 package at 2.125 bits/weight, evaluated in whole-utterance offline mode and 1\,s growing-buffer re-decoding with LocalAgreement-2~\cite{machacek2023whisperstreaming} using its best per-device thread setting) and six open baselines on \texttt{sherpa-onnx}.

\begin{table}[htb!]
  \centering
  \caption{English phone RTF (lower is better). \NameEn{} on stock \texttt{sherpa-onnx} v2.0.2 (released 0.96\,s INT8 export) is evaluated on the 40-utterance English set across all six phones (parentheses give completed utterances when $<40$); all other rows use the 7.744\,s utterance. The rightmost column reports POP 7 RTF relative to \NameEn{} (proprietary) on the shared 7.744\,s utterance.}
  \label{tab:phone-en-rtf}
  \small
  \resizebox{\linewidth}{!}{%
  \begin{tabular}{lrrrrrrr}
    \toprule
    System & iPhone & S25 & Pixel 8 & CAMON & Moto & POP 7 & POP 7 vs.\ proprietary \\
    \midrule
    \VNFocus{\NameEn{}, proprietary (0.32\,s)} & \textbf{0.0059} & \textbf{0.0169} & \textbf{0.0165} & \textbf{0.0158} & \textbf{0.0651} & \textbf{0.1326} & \textbf{1.0$\times$} \\
    \VNFocus{\NameEn{}, sherpa-onnx (0.96\,s, INT8)} & 0.0182 & 0.0258 & 0.1193 & 0.0538 & 0.1581 & 0.4678 (39) & -- \\
    Whistle, 1\,s re-decoding & 0.0373 & 0.0444 & 0.1227 & 0.1186 & 0.3998 & 1.1101 & 8.4$\times$ slower \\
    X-ASR-zh-en (stream) & 0.0273 & -- & -- & 0.1000 & -- & 0.9314 & 7.0$\times$ slower \\
    Zipformer-20M (LibriSpeech) & 0.0153 & -- & -- & 0.0718 & -- & 0.5784 & 4.4$\times$ slower \\
    \midrule
    Whistle, offline & 0.0075 & 0.0067 & 0.0205 & 0.0189 & 0.0588 & 0.1689 & 1.3$\times$ slower \\
    Moonshine Base-EN v2~\cite{jeffries2024moonshine,king2025flavors} & 0.0181 & -- & -- & 0.0542 & -- & 0.6065 & 4.6$\times$ slower \\
    SenseVoiceSmall & 0.0223 & -- & -- & 0.0676 & -- & 0.9663 & 7.3$\times$ slower \\
    Whisper base.en & 0.0557 & -- & -- & 0.1811 & -- & 2.2518 & 17.0$\times$ slower \\
    Whisper small & 0.1803 & -- & -- & 0.6211 & -- & 6.3896 & 48.2$\times$ slower \\
    \bottomrule
  \end{tabular}}
\end{table}

On stock \texttt{sherpa-onnx}, our released 0.96\,s INT8 ONNX export runs faster than real time across all six phones (0.0182--0.4678 RTF). With the proprietary 0.32\,s build (25.1\,MB package), \NameEn{} streams at 0.0059--0.1326 RTF; Whistle 1\,s re-decoding requires 2.6--8.4$\times$ higher RTF and falls behind real time on the POP 7 (1.1101), while offline Whistle emits text only after the full clip ends (\cref{tab:phone-en-rtf}).

\begin{table}[htb!]
  \centering
  \caption{English phone latency and memory on the 7.744\,s utterance (30\,ms leading silence): \textbf{\NameEn{} (proprietary, 0.32\,s)} versus Whistle 1\,s re-decoding (proprietary / Whistle). Columns: \textbf{First tentative} = time to first displayed word (equal to stable for our monotonic causal transducer); \textbf{First stable} = time to first committed word; \textbf{Stable speedup} = Whistle divided by proprietary on first stable word; \textbf{Init} = in-process engine initialization time; \textbf{Peak} = peak memory (iOS \texttt{phys\_footprint} / Android PSS).}
  \label{tab:phone-en-resources}
  \small
  \setlength{\tabcolsep}{4.5pt}
  \resizebox{\linewidth}{!}{%
  \begin{tabular}{lrrrrr}
    \toprule
    Device & First tentative (s) & First stable (s) & Stable speedup & Init (ms) & Peak (MiB) \\
    \midrule
    iPhone 16 Pro & \textbf{0.81} / 1.02 & \textbf{0.81} / 3.03 & \VNFocus{3.7$\times$ faster} & \textbf{3.35} / 8.62 & \textbf{32.4} / 48.0 \\
    S25 Ultra & \textbf{0.81} / 1.02 & \textbf{0.81} / 3.03 & \VNFocus{3.7$\times$ faster} & 13.69 / 13.68 & 114.9 / 105.4 \\
    Pixel 8 & \textbf{0.82} / 1.05 & \textbf{0.82} / 3.10 & \VNFocus{3.8$\times$ faster} & \textbf{13.55} / 23.52 & 125.4 / 106.8 \\
    CAMON 40 Pro & \textbf{0.83} / 1.05 & \textbf{0.83} / 3.11 & \VNFocus{3.7$\times$ faster} & \textbf{6.32} / 17.03 & \textbf{111.7} / 146.5 \\
    Moto G05 & \textbf{0.83} / 1.16 & \textbf{0.83} / 3.32 & \VNFocus{4.0$\times$ faster} & \textbf{9.86} / 32.33 & 97.2 / 95.5 \\
    POP 7 & \textbf{0.84} / 1.33 & \textbf{0.84} / 3.86 & \VNFocus{4.6$\times$ faster} & \textbf{16.35} / 101.94 & \textbf{50.4} / 57.8 \\
    \bottomrule
  \end{tabular}}
\end{table}

Because our causal transducer emits words monotonically without rollback, its first tentative and first stable word coincide at 0.81--0.84\,s on the 0.32\,s proprietary build (\cref{tab:phone-en-resources}). Whistle displays its first tentative word at 1.02--1.33\,s (1.3--1.6$\times$ slower) and commits its first stable word under LocalAgreement-2 at 3.03--3.86\,s (3.7--4.6$\times$ slower). On the same 7.744\,s utterance, the released 0.96\,s INT8 ONNX export on stock \texttt{sherpa-onnx} commits its first word in 1.16\,s on iPhone 16 Pro (reflecting the larger 0.96\,s chunk window, versus 0.85\,s for a 0.32\,s INT8 ONNX export); Android \texttt{sherpa-onnx} runs evaluated the 40-utterance set and did not separately time single-utterance first-word latency.

\section{Release}

We release \NameZh{} and \NameEn{}---covering both 0.96\,s streaming and full-context offline exports in ONNX (FP32 and dynamic INT8) and 8-bit MNN, with SHA-256 checksums---under the \textbf{VoxNexus ASR Community License 1.0} (free for evaluation, research, and non-commercial use; free commercial-use registration at \url{https://voxnexus.ai/community-license/register}), together with our open-source C/C++ MNN runtime (\url{https://github.com/VoxNexusAI/VoxNexus-sherpa-mnn}), an open-source cross-platform demo app (\url{https://github.com/VoxNexusAI/VoxNexus-ASR-Demo}), a live comparison Space (\url{https://huggingface.co/spaces/voxnexusai/voxnexus-asr-demo}), and \Bench{} (\url{https://github.com/VoxNexusAI/voxnexus-asr-bench}). Model repositories are hosted at \url{https://huggingface.co/collections/voxnexusai/voxnexus-asr} (\url{https://huggingface.co/voxnexusai/VoxNexus-ASR-zh-28M-v1} and \url{https://huggingface.co/voxnexusai/VoxNexus-ASR-en-24M-v1}). The VoxNexus-proprietary engine and the larger proprietary reference models (VoxNexus-ASR-zh-72M-v1 and VoxNexus-ASR-en-65M-v1) are not part of this open release.

\section{Conclusion}

On-device speech recognition does not have to choose between accurate and cheap, and its evaluation should not stop at clean read speech. Our main findings are:
\begin{itemize}
  \item \textbf{Accuracy and dual-mode cost.} From a single set of sub-30M weights, \NameEn{} reaches 8.38\% offline / 9.41\% streaming WER on the official nine-set Open ASR Leaderboard (8.03\% / 9.00\% on the seven public sets), and \NameZh{}/\NameEn{} reach 12.76\%/13.09\% at 0.96\,s streaming on \Bench{}---1.68/0.87 points below matched-chunk 154M X-ASR---and 11.35\%/11.81\% offline (\cref{tab:openasr,tab:openvn-streaming-main,tab:openvn-offline-main,tab:openvn-offline-en}). Switching the same weights from offline to 0.96\,s streaming costs roughly 1--1.4 points.
  \item \textbf{What \Bench{} reveals.} Rankings on the seven-set Open ASR subset do not transfer: four 0.18B--1B models that beat \NameEn{} on those seven sets fall behind it across all 27 \Bench{} English components.
  \item \textbf{Multi-domain robustness and source of gains.} Gains concentrate on noisy/far-field conversation, accents, code-switching, and child/senior speech---where our models overtake far larger baselines such as Paraformer-large, Fun-ASR-Nano-2512, ARK-ASR-0.6B, Canary-1B-v2, Whisper large-v3-turbo, and X2Streaming-ASR, while X-ASR remains stronger on clean read speech and Chinese Mandarin domain-specific speech (\cref{tab:scenario})---consistent with multi-scenario data coverage and training recipe, rather than architecture, driving performance.
  \item \textbf{Accuracy--latency trade-off.} Each halving of the streaming chunk costs 0.50--0.79 points at the default 3.84\,s left context (\cref{tab:chunk}); in English streaming, causal decoding commits its first word in 0.81--0.84\,s on the 0.32\,s proprietary build (1.3--1.6$\times$ faster than the first tentative word and 3.7--4.6$\times$ faster than the first stable word of sliding-window Cactus Whistle), and in 1.16\,s on iPhone 16 Pro for the released 0.96\,s INT8 ONNX export.
  \item \textbf{On-device cost.} Across all six phones down to a 2\,GB, 32-bit entry device, released quantized exports stay faster than real time on open-source runtimes (\texttt{VoxNexus-sherpa-mnn} and stock \texttt{sherpa-onnx}), while the VoxNexus-proprietary engine reaches 7.5--185$\times$ real time within 2.4--16.4\,ms initialization and 16--145\,MiB peak memory (\cref{sec:efficiency}).
\end{itemize}
We release the models and \Bench{} in the hope that \Bench{} becomes a shared benchmark for on-device Chinese Mandarin and English speech recognition.

\ReportReferences{references}

\ReportAppendices

\section{Complete \Bench{} Results}
\label{app:effect-openvn}

The tables cover 38 Chinese Mandarin and 77 English scored configurations, including commercial APIs ranked alongside offline models. Model--mode rows are ordered by macro error within streaming and offline groups. Parameter counts reflect deduplicated total parameters (excluding double-counted tied output embeddings). The symbols $^*$, $^\dagger$, $^\parallel$, and $^\S$ mark estimated counts, whole-utterance decoding on a streaming architecture, an additional 1.30B tokenizer for MiMo-V2.5-ASR, and model package size instead of a parameter count, respectively. Nemotron's reported chunk is shown for reference with its whole-utterance decoding flag.

\begin{table}[htb!]
  \centering
  \caption{\Bench{} Chinese Mandarin CER (\%) across all tested configurations, rows 1--24 of 38.}
  \label{tab:openvn-zh}
  \small
  \begin{tabular}{llrlr}
    \toprule
    Model & Access & Params or size & Mode & CER $\downarrow$ \\
    \midrule
    Confucius4-R2T2~\cite{confucius4r2t2} & Open & 2.04B & stream 0.16\,s & 10.85 \\
    \VNFocus{\NameZh{}} & Open & 28M & stream 0.96\,s & \textbf{12.76} \\
    X-ASR-zh-en~\cite{xasr2026} & Open & $\approx$154M$^*$ & stream 1.92\,s & 13.00 \\
    X2Streaming-ASR-4B-1009~\cite{x2streaming2026} & Open & 4.43B & stream 0.08\,s & 14.27 \\
    X-ASR-zh-en & Open & $\approx$154M$^*$ & stream 0.96\,s & 14.44 \\
    Xiaomi Zipformer Small~\cite{kang2026zipformersmall,yao2024zipformer} & Open & 35M$^*$ & stream 1.28\,s & 16.39 \\
    Zipformer Small CTC (zh)~\cite{csukuangfj2025zipformerctczh,yao2024zipformer} & Open & $\approx$23M$^*$ & stream 0.64\,s & 24.38 \\
    Zipformer-14M (zh)~\cite{marcoyang2023zipformer14m,yao2024zipformer} & Open & 14M & stream 0.32\,s & 28.22 \\
    Moonshine streaming-tiny-zh~\cite{moonshine2026streaming} & Open & 27M & stream 0.5\,s & 32.85 \\
    Vosk small cn 0.22~\cite{alphacephei_vosk} & Open & 66\,MB$^{\S}$ & stream 0.2\,s & 44.30 \\
    \midrule
    FireRedASR2-AED~\cite{xu2026fireredasr2s} & Open & $\approx$1.1B$^*$ & offline & 8.00 \\
    FireRedASR2-LLM & Open & 8.3B$^*$ & offline & 8.03 \\
    Commercial Cloud ASR API (ZH) & API & n/a & offline & 8.61 \\
    Qwen3-ASR-1.7B~\cite{shi2026qwen3asr} & Open & 2.04B & offline & 9.36 \\
    VoxNexus-ASR-zh-72M-v1 & Proprietary & 72M & offline & 9.44 \\
    Confucius4-R2T2 & Open & 2.04B & offline & 9.94 \\
    MiMo-V2.5-ASR~\cite{xiaomi2026mimo} & Open & 8.02B$^{\parallel}$ & offline & 9.96 \\
    Qwen3-ASR-0.6B & Open & 780M & offline & 10.50 \\
    Fun-ASR-Nano-2512~\cite{an2025funasr} & Open & 830M & offline & 10.86 \\
    Paraformer-large~\cite{gao2023funasr,gao2022paraformer} & Open & 220M$^*$ & offline & 11.16 \\
    ARK-ASR-0.6B~\cite{lin2026opd} & Open & 1.15B & offline & 11.32 \\
    \VNFocus{\NameZh{}} & Open & 28M & offline & \textbf{11.35} \\
    SenseVoiceSmall~\cite{funaudiollm2024} & Open & 234M$^*$ & offline & 11.54 \\
    auden-asr-zh-en~\cite{auden2025asrzhen} & Open & 176M & offline & 11.82 \\
    \bottomrule
  \end{tabular}
\end{table}

\begin{table}[htb!]
  \centering
  \caption{\Bench{} Chinese Mandarin CER (\%) across all tested configurations, rows 25--38 of 38.}
  \label{tab:openvn-zh-2}
  \small
  \begin{tabular}{llrlr}
    \toprule
    Model & Access & Params or size & Mode & CER $\downarrow$ \\
    \midrule
    Audio8-ASR-0.1B & Open & 324M(LM 0.10B) & offline & 12.89 \\
    Paraformer~\cite{damo2022paraformer,gao2022paraformer} & Open & 71M & offline & 13.64 \\
    Dolphin base~\cite{meng2025dolphin} & Open & 140M$^*$ & offline & 17.52 \\
    OWSM-CTC v4 1B~\cite{peng2025owsmv4,peng2024owsmctc} & Open & 1.01B & offline & 22.46 \\
    Moonshine base-zh~\cite{king2025flavors} & Open & 61M & offline & 26.75 \\
    omniASR-CTC-1B-v2~\cite{omnilingual2025} & Open & 976M & offline & 26.78 \\
    Nemotron 3.5 ASR Streaming 0.6B~\cite{nvidia2026nemotron35} & Open & 638M & stream 0.32\,s$^\dagger$ & 27.26 \\
    Whisper large-v3-turbo~\cite{radford2023whisper} & Open & 809M & offline & 30.91 \\
    Moonshine streaming-tiny-zh & Open & 27M & offline$^\dagger$ & 30.92 \\
    Moonshine tiny-zh & Open & 27M & offline & 32.14 \\
    omniASR-CTC-300M-v2 & Open & 326M & offline & 33.13 \\
    Whisper small & Open & 244M & offline & 34.49 \\
    Whisper base & Open & 74M & offline & 60.71 \\
    Whisper tiny & Open & 39M & offline & 95.56 \\
    \bottomrule
  \end{tabular}
\end{table}

\begin{table}[htb!]
  \centering
  \caption{\Bench{} English WER (\%) across all tested configurations, rows 1--39 of 77.}
  \label{tab:openvn-en}
  \footnotesize
  \renewcommand{\arraystretch}{0.92}
  \begin{tabular}{llrlr}
    \toprule
    Model & Access & Params or size & Mode & WER $\downarrow$ \\
    \midrule
    Confucius4-R2T2~\cite{confucius4r2t2} & Open & 2.04B & stream 0.16\,s & 11.32 \\
    X-ASR-zh-en~\cite{xasr2026} & Open & $\approx$154M$^*$ & stream 1.92\,s & 12.89 \\
    \VNFocus{\NameEn{}} & Open & 24M & stream 0.96\,s & \textbf{13.09} \\
    X-ASR-zh-en & Open & $\approx$154M$^*$ & stream 0.96\,s & 13.96 \\
    X2Streaming-ASR-4B-1009~\cite{x2streaming2026} & Open & 4.43B & stream 0.08\,s & 14.77 \\
    asr4all-l~\cite{asr4all} & Open & 97.0M & stream 0.64\,s & 17.15 \\
    Moonshine streaming-medium~\cite{moonshine2026streaming} & Open & 266M & stream 0.5\,s & 18.98 \\
    asr4all-m & Open & 55.8M & stream 0.64\,s & 19.26 \\
    Moonshine streaming-small & Open & 140M & stream 0.5\,s & 20.85 \\
    Xiaomi Zipformer Small~\cite{kang2026zipformersmall,yao2024zipformer} & Open & 35M$^*$ & stream 1.28\,s & 22.59 \\
    asr4all-s & Open & 28.2M & stream 0.64\,s & 22.76 \\
    Moonshine streaming-tiny & Open & 44M & stream 0.5\,s & 29.12 \\
    Vosk small en-us 0.15~\cite{alphacephei_vosk} & Open & 68\,MB$^{\S}$ & stream 0.2\,s & 38.43 \\
    Zipformer-20M (LibriSpeech)~\cite{desh2023zipformer20m,yao2024zipformer} & Open & 20M & stream 0.32\,s & 47.11 \\
    \midrule
    Commercial Cloud ASR API A (EN) & API & n/a & offline & 9.16 \\
    Qwen3-ASR-1.7B~\cite{shi2026qwen3asr} & Open & 2.04B & offline & 9.63 \\
    Cohere Transcribe (03-2026)~\cite{cohere2026transcribe} & Open & 2.07B & offline & 9.98 \\
    ARK-ASR-0.6B~\cite{lin2026opd} & Open & 1.15B & offline & 10.18 \\
    VoxNexus-ASR-en-65M-v1 & Proprietary & 65.3M & offline & 10.21 \\
    granite-speech-5.0-470m-turboctc-nc~\cite{ibm2026granite50} & Open & 473M & offline & 10.28 \\
    Qwen3-Omni-30B-A3B-Instruct~\cite{xu2025qwen3omni} & Open & 30B (3B active) & offline & 10.44 \\
    Kroko-ASR-XL-EN-Offline~\cite{banafo2026kroko} & Open & 148M & offline & 10.52 \\
    Hojo-ASR-V1~\cite{hojo2026asr} & Open & 5.19B & offline & 10.54 \\
    Parakeet TDT 0.6B v3~\cite{sekoyan2025canary} & Open & 627M & offline & 10.55 \\
    Confucius4-R2T2 & Open & 2.04B & offline & 10.58 \\
    Parakeet TDT 0.6B v2~\cite{xu2023tdt,rekesh2023fastconformer} & Open & 600M$^*$ & offline & 10.59 \\
    Commercial Cloud ASR API B (EN) & API & n/a & offline & 10.73 \\
    Qwen3-ASR-0.6B & Open & 780M & offline & 10.76 \\
    MOSS-Transcribe-Diarize~\cite{mosi2026moss} & Open & 909M & offline & 10.88 \\
    granite-speech-5.0-470m-turboctc & Open & 473M & offline & 10.97 \\
    Canary-Qwen-2.5B~\cite{nvidia2025canaryqwen} & Open & 2.56B & offline & 11.05 \\
    Distil-Whisper large-v3.5~\cite{gandhi2023distilwhisper} & Open & 756M & offline & 11.30 \\
    Phonon-2~\cite{fermion2026phonon2} & Open & 627M & offline & 11.77 \\
    \VNFocus{\NameEn{}} & Open & 24M & offline & \textbf{11.81} \\
    Nemotron Speech Streaming EN 0.6B~\cite{nvidia2025nemotron} & Open & 618M & stream 1.12\,s$^\dagger$ & 11.98 \\
    Canary-1B-v2 & Open & 980M & offline & 12.55 \\
    Zipformer CR-CTC Transducer XL 290M~\cite{soundsgoodai2026zipformerxl,yao2025crctc} & Open & 289M & offline & 12.55 \\
    Canary-180M-Flash~\cite{zelasko2025canaryflash} & Open & 182M & offline & 12.72 \\
    Parakeet TDT-CTC 110M & Open & 114M & offline & 13.15 \\
    \bottomrule
  \end{tabular}
\end{table}

\begin{table}[htb!]
  \centering
  \caption{\Bench{} English WER (\%) across all tested configurations, rows 40--77 of 77.}
  \label{tab:openvn-en-2}
  \footnotesize
  \renewcommand{\arraystretch}{0.92}
  \begin{tabular}{llrlr}
    \toprule
    Model & Access & Params or size & Mode & WER $\downarrow$ \\
    \midrule
    Whisper large-v3-turbo~\cite{radford2023whisper} & Open & 809M & offline & 13.57 \\
    Audio8-ASR-0.1B & Open & 324M(LM 0.10B) & offline & 13.90 \\
    SenseVoiceSmall~\cite{funaudiollm2024} & Open & 234M$^*$ & offline & 14.19 \\
    OWSM-CTC v4 1B~\cite{peng2025owsmv4,peng2024owsmctc} & Open & 1.01B & offline & 14.40 \\
    Moonshine streaming-medium & Open & 266M & offline$^\dagger$ & 14.54 \\
    TranscribePsy-250M-EU-sub~\cite{liu2026cafe} & Open & 254M & offline & 14.83 \\
    auden-asr-zh-en~\cite{auden2025asrzhen} & Open & 176M & offline & 15.17 \\
    asr4all-l & Open & 97.0M & offline & 15.24 \\
    Whisper small.en & Open & 244M & offline & 15.34 \\
    Distil-Whisper small.en & Open & 166M & offline & 15.46 \\
    Nemotron 3.5 ASR Streaming 0.6B~\cite{nvidia2026nemotron35} & Open & 638M & stream 0.32\,s$^\dagger$ & 15.59 \\
    Whisper small & Open & 244M & offline & 16.07 \\
    Moonshine streaming-small & Open & 140M & offline$^\dagger$ & 16.25 \\
    niagara-84m~\cite{abr2026niagara} & Open & 84M$^*$ & offline & 16.34 \\
    asr4all-m & Open & 55.8M & offline & 17.37 \\
    Conformer-CTC Medium~\cite{gulati2020conformer,nvidia2023conformerctc} & Open & 30M & offline & 17.59 \\
    niagara-38m & Open & 38M & offline & 18.10 \\
    Moonshine base~\cite{jeffries2024moonshine} & Open & 61M & offline & 18.18 \\
    Whisper base.en & Open & 74M & offline & 20.55 \\
    Conformer-CTC Small & Open & 13M & offline & 20.57 \\
    omniASR-CTC-1B-v2~\cite{omnilingual2025} & Open & 976M & offline & 20.67 \\
    niagara-19m & Open & 19M & offline & 20.69 \\
    asr4all-s & Open & 28.2M & offline & 20.87 \\
    Whisper base & Open & 74M & offline & 21.46 \\
    Whistle~\cite{cactus2026whistle} & Open & 55M & offline & 22.47 \\
    Moonshine tiny & Open & 27M & offline & 23.00 \\
    Whisper tiny.en & Open & 39M & offline & 24.63 \\
    niagara-9m & Open & 9M$^*$ & offline & 24.71 \\
    Moonshine streaming-tiny & Open & 44M & offline$^\dagger$ & 24.82 \\
    QuartzNet15x5~\cite{kriman2020quartznet} & Open & 19M & offline & 25.80 \\
    Whisper tiny & Open & 39M & offline & 28.99 \\
    omniASR-CTC-300M-v2 & Open & 326M & offline & 29.97 \\
    Paraformer-large~\cite{gao2023funasr,gao2022paraformer} & Open & 220M$^*$ & offline & 31.02 \\
    Wav2Vec2-Base-960h~\cite{baevski2020wav2vec2} & Open & 94M & offline & 38.67 \\
    Paraformer~\cite{damo2022paraformer,gao2022paraformer} & Open & 71M & offline & 38.83 \\
    Citrinet-256~\cite{majumdar2021citrinet} & Open & 10M & offline & 46.52 \\
    femto-asr~\cite{igorktech2026femto} & Open & 2.4M & offline & 59.59 \\
    AuroraASR-1M~\cite{aurora2026asr} & Open & 0.95M & offline & 61.11 \\
    \bottomrule
  \end{tabular}
\end{table}

\begin{table}[htb!]
  \centering
  \caption{Complete \Bench{} Chinese Mandarin per-scenario CER (\%) for all $\le$300M models (21 configurations: 8 streaming, 13 offline), sorted by Macro CER within each mode. Column definitions match \cref{tab:scenario}. $^*$Baseline parameter estimate; $^\dagger$whole-utterance decoding on a streaming architecture; $^\ddagger$proprietary model (not open-sourced); $^\S$model package size; $^\flat$per-scenario breakdown from the pre-30\,s-rescore snapshot (overall macro differs by 0.01 points from \cref{tab:openvn-zh}).}
  \label{tab:scenario-app-zh}
  \footnotesize
  \renewcommand{\arraystretch}{0.88}
  \setlength{\tabcolsep}{4.5pt}
  \resizebox{\linewidth}{!}{%
  \begin{tabular}{@{}llrrrrrrr@{}}
    \toprule
    Model (mode) & Params & Read & Conv. & Accent & Domain & CS & Child/Sen. & Macro \\
    \midrule
    \VNFocus{\NameZh{} (stream 0.96\,s)} & \textbf{28M} & 6.32 & \textbf{17.01} & 10.73 & 7.33 & 9.75 & 15.20 & 12.76 \\
    X-ASR-zh-en (stream 1.92\,s) & 154M$^*$ & 4.46 & 17.83 & 13.35 & 5.64 & 9.74 & 16.70 & 13.00 \\
    X-ASR-zh-en (stream 0.96\,s) & 154M$^*$ & 4.79 & 19.43 & 16.31 & 6.37 & 10.97 & 19.03 & 14.44 \\
    Xiaomi Zipformer Small (stream 1.28\,s) & 35M$^*$ & 7.29 & 21.97 & 14.54 & 9.05 & 12.36 & 20.16 & 16.39 \\
    Zipformer-CTC-23M (zh) (stream 0.64\,s) & 23M$^*$ & 9.11 & 29.78 & 21.13 & 12.00 & 27.24 & 31.70 & 24.38 \\
    Zipformer-14M (zh) (stream 0.32\,s) & 14M & 12.53 & 33.08 & 25.42 & 16.34 & 35.46 & 32.56 & 28.22 \\
    Moonshine streaming-tiny-zh (stream 0.5\,s) & 27M & 9.38 & 42.77 & 30.17 & 18.04 & 32.07 & 41.43 & 32.85 \\
    Vosk small cn 0.22 (stream 0.2\,s) & 66\,MB$^\S$ & 13.83 & 57.51 & 35.61 & 30.55 & 48.20 & 47.67 & 44.30 \\
    \midrule
    \VNFocus{VoxNexus-ASR-zh-72M-v1$^\ddagger$ (offline)} & \textbf{72M} & 3.41 & \textbf{12.95} & 8.30 & 4.39 & 7.75 & 11.57 & 9.44 \\
    Paraformer-large (offline) & 220M$^*$ & 3.66 & 15.86 & 9.36 & 4.54 & 9.59 & 12.72 & 11.16 \\
    \VNFocus{\NameZh{} (offline)} & \textbf{28M} & 5.42 & 15.16 & 9.81 & 6.37 & 8.79 & 13.53 & 11.35 \\
    SenseVoiceSmall$^\flat$ (offline) & 234M$^*$ & 4.31 & 16.24 & 9.49 & 5.38 & 9.38 & 13.24 & 11.55 \\
    auden-asr-zh-en (offline) & 176M & 3.75 & 16.48 & 10.25 & 4.71 & 11.19 & 13.31 & 11.82 \\
    Paraformer (offline) & 71M & 5.57 & 18.62 & 11.02 & 6.79 & 12.54 & 14.98 & 13.64 \\
    Dolphin base (offline) & 140M$^*$ & 6.82 & 21.95 & 13.79 & 9.68 & 19.89 & 20.47 & 17.52 \\
    Moonshine base-zh (offline) & 61M & 18.34 & 32.78 & 19.33 & 12.53 & 27.92 & 29.84 & 26.75 \\
    Moonshine streaming-tiny-zh (offline$^\dagger$) & 27M & 7.77 & 40.72 & 29.21 & 15.32 & 30.61 & 39.26 & 30.92 \\
    Moonshine tiny-zh (offline) & 27M & 10.05 & 40.91 & 28.07 & 14.27 & 37.33 & 38.91 & 32.14 \\
    Whisper small (offline) & 244M & 11.45 & 40.83 & 33.01 & 16.32 & 41.16 & 46.58 & 34.49 \\
    Whisper base (offline) & 74M & 20.10 & 67.56 & 57.28 & 26.52 & 80.92 & 86.77 & 60.71 \\
    Whisper tiny (offline) & 39M & 30.57 & 105.57 & 86.17 & 39.12 & 154.39 & 115.76 & 95.56 \\
    \bottomrule
  \end{tabular}}
\end{table}

\begin{table}[htb!]
  \centering
  \caption{Complete \Bench{} English per-scenario WER (\%) for all $\le$300M models (50 configurations: 12 streaming, 38 offline), sorted by Macro WER within each mode. Column definitions match \cref{tab:scenario}. $^*$Baseline parameter estimate; $^\dagger$whole-utterance decoding on a streaming architecture; $^\ddagger$proprietary model (not open-sourced); $^\S$model package size; $^\flat$per-scenario breakdown from the pre-rescore snapshot (overall macro differs by 0.07--1.10 points from \cref{tab:openvn-en,tab:openvn-en-2}).}
  \label{tab:scenario-app-en}
  \scriptsize
  \renewcommand{\arraystretch}{0.84}
  \setlength{\tabcolsep}{4pt}
  \resizebox{\linewidth}{!}{%
  \begin{tabular}{@{}llrrrrrrr@{}}
    \toprule
    Model (mode) & Params & Read & Conv. & Accent & Domain & AMI-SDM & MMCSG-far & Macro \\
    \midrule
    X-ASR-zh-en (stream 1.92\,s) & 154M$^*$ & 5.16 & \textbf{17.06} & 16.80 & 12.97 & \textbf{32.18} & \textbf{21.32} & 12.89 \\
    \VNFocus{\NameEn{} (stream 0.96\,s)} & \textbf{24M} & 6.76 & 17.75 & 16.48 & 11.13 & 32.87 & 22.02 & 13.09 \\
    X-ASR-zh-en (stream 0.96\,s) & 154M$^*$ & 5.69 & 18.36 & 18.31 & 13.88 & 34.04 & 22.72 & 13.96 \\
    asr4all-l (stream 0.64\,s) & 97.0M & 7.05 & 23.91 & 23.78 & 15.04 & 38.50 & 43.14 & 17.15 \\
    Moonshine streaming-medium (stream 0.5\,s) & 266M & 6.56 & 26.84 & 25.50 & 16.64 & 44.85 & 45.83 & 18.98 \\
    asr4all-m (stream 0.64\,s) & 55.8M & 7.79 & 26.91 & 26.43 & 17.04 & 41.93 & 54.11 & 19.26 \\
    Moonshine streaming-small (stream 0.5\,s) & 140M & 7.75 & 28.61 & 28.12 & 18.78 & 47.93 & 47.05 & 20.85 \\
    Xiaomi Zipformer Small (stream 1.28\,s) & 35M$^*$ & 12.44 & 27.22 & 29.94 & 24.54 & 43.62 & 37.32 & 22.59 \\
    asr4all-s (stream 0.64\,s) & 28.2M & 10.35 & 30.25 & 31.53 & 21.16 & 46.38 & 52.88 & 22.76 \\
    Moonshine streaming-tiny (stream 0.5\,s) & 44M & 13.57 & 36.24 & 39.94 & 27.62 & 57.58 & 55.39 & 29.12 \\
    Vosk small en-us 0.15 (stream 0.2\,s) & 68\,MB$^\S$ & 17.72 & 46.19 & 48.01 & 40.42 & 67.64 & 65.64 & 38.43 \\
    Zipformer-20M (en) (stream 0.32\,s) & 20M & 29.23 & 59.92 & 52.81 & 45.42 & 81.19 & 83.85 & 47.11 \\
    \midrule
    \VNFocus{VoxNexus-ASR-en-65M-v1$^\ddagger$ (offline)} & \textbf{65.3M} & 4.09 & \textbf{15.03} & 11.71 & 9.65 & 28.30 & \textbf{17.75} & 10.21 \\
    Kroko-ASR-XL-EN-Offline (offline) & 148M & 2.94 & 15.73 & 13.54 & 9.62 & 27.34 & 27.98 & 10.52 \\
    \VNFocus{\NameEn{} (offline)} & \textbf{24M} & 5.74 & 16.21 & 14.27 & 10.69 & 30.50 & 19.77 & 11.81 \\
    Zipformer CR-CTC XL 290M (offline) & 289M & 2.95 & 17.68 & 15.98 & 13.85 & \textbf{23.12} & 19.38 & 12.55 \\
    Canary-180M-Flash$^\flat$ (offline) & 182M & 3.28 & 19.53 & 14.89 & 11.22 & 38.25 & 22.04 & 12.63 \\
    Parakeet TDT-CTC 110M (offline) & 114M & 4.11 & 19.61 & 15.70 & 12.03 & 36.10 & 24.72 & 13.15 \\
    SenseVoiceSmall$^\flat$ (offline) & 234M$^*$ & 5.41 & 18.97 & 18.16 & 15.74 & 31.17 & 26.62 & 14.26 \\
    Moonshine streaming-medium (offline$^\dagger$) & 266M & 4.56 & 19.78 & 20.41 & 13.15 & 30.84 & 27.93 & 14.54 \\
    TranscribePsy-250M-EU-sub (offline) & 254M & 4.05 & 20.12 & 20.05 & 14.07 & 35.57 & 29.84 & 14.83 \\
    auden-asr-zh-en (offline) & 176M & 3.08 & 20.80 & 21.00 & 15.56 & 34.09 & 26.23 & 15.17 \\
    asr4all-l (offline) & 97.0M & 5.63 & 21.38 & 20.99 & 13.75 & 34.71 & 37.86 & 15.24 \\
    Whisper small.en (offline) & 244M & 4.94 & 22.45 & 18.54 & 14.63 & 37.34 & 38.85 & 15.34 \\
    Distil-Whisper small.en (offline) & 166M & 5.56 & 21.80 & 19.96 & 14.64 & 36.35 & 31.61 & 15.46 \\
    Whisper small (offline) & 244M & 5.19 & 23.60 & 19.18 & 15.05 & 39.73 & 40.54 & 16.07 \\
    Moonshine streaming-small (offline$^\dagger$) & 140M & 5.50 & 21.64 & 23.03 & 14.66 & 34.42 & 29.70 & 16.25 \\
    niagara-84m (offline) & 84M$^*$ & 6.36 & 22.65 & 21.66 & 15.88 & 38.19 & 34.92 & 16.34 \\
    asr4all-m (offline) & 55.8M & 6.62 & 24.45 & 23.74 & 15.60 & 38.37 & 49.70 & 17.37 \\
    Conformer-CTC Medium (offline) & 30M & 5.25 & 24.49 & 21.51 & 18.09 & 42.62 & 38.55 & 17.59 \\
    niagara-38m (offline) & 38M & 7.80 & 23.98 & 24.15 & 18.25 & 39.87 & 31.81 & 18.10 \\
    Moonshine base (offline) & 61M & 7.13 & 25.16 & 23.22 & 16.47 & 41.71 & 29.89 & 18.18 \\
    Whisper base.en (offline) & 74M & 6.81 & 28.50 & 27.39 & 19.21 & 48.84 & 45.23 & 20.55 \\
    Conformer-CTC Small (offline) & 13M & 7.08 & 27.47 & 24.91 & 21.67 & 46.89 & 40.16 & 20.57 \\
    niagara-19m (offline) & 19M & 9.33 & 27.25 & 27.55 & 20.52 & 43.60 & 36.05 & 20.69 \\
    asr4all-s (offline) & 28.2M & 9.11 & 27.87 & 28.91 & 19.67 & 42.98 & 48.75 & 20.87 \\
    Whisper base (offline) & 74M & 8.73 & 30.23 & 28.94 & 17.14 & 52.90 & 43.59 & 21.46 \\
    Whistle (offline) & 55M & 8.38 & 29.65 & 29.27 & 21.62 & 48.99 & 33.06 & 22.47 \\
    Moonshine tiny (offline) & 27M & 9.36 & 30.34 & 29.34 & 22.53 & 49.83 & 37.69 & 23.00 \\
    Whisper tiny.en (offline) & 39M & 10.49 & 31.46 & 34.65 & 23.17 & 51.95 & 45.06 & 24.63 \\
    niagara-9m (offline) & 9M$^*$ & 12.39 & 31.19 & 32.77 & 25.18 & 46.56 & 39.26 & 24.71 \\
    Moonshine streaming-tiny (offline$^\dagger$) & 44M & 10.71 & 30.13 & 36.31 & 24.01 & 45.82 & 43.38 & 24.82 \\
    QuartzNet15x5 (offline) & 19M & 9.42 & 30.93 & 32.77 & 29.34 & 51.54 & 35.99 & 25.80 \\
    Whisper tiny (offline) & 39M & 12.20 & 37.93 & 41.10 & 24.39 & 63.00 & 48.16 & 28.99 \\
    Paraformer-large$^\flat$ (offline) & 220M$^*$ & 18.93 & 36.94 & 34.59 & 30.83 & 53.23 & 40.14 & 29.92 \\
    Wav2Vec2-Base-960h (offline) & 94M & 8.91 & 48.87 & 49.82 & 40.83 & 71.79 & 57.28 & 38.67 \\
    Paraformer (offline) & 71M & 25.12 & 46.76 & 46.30 & 40.08 & 57.65 & 47.57 & 38.83 \\
    Citrinet-256 (offline) & 10M & 17.59 & 57.65 & 54.44 & 48.92 & 75.27 & 64.71 & 46.52 \\
    femto-asr (offline) & 2.4M & 32.02 & 68.65 & 68.50 & 62.04 & 85.40 & 87.86 & 59.59 \\
    AuroraASR-1M (offline) & 0.95M & 25.22 & 69.17 & 72.56 & 65.81 & 86.77 & 76.21 & 61.11 \\
    \bottomrule
  \end{tabular}}
\end{table}

\FloatBarrier
\section{\Bench{} Components and Data Preparation}
\label{app:openvn-prep}

\Cref{tab:openvn-comp-zh,tab:openvn-comp-en} list every component of \Bench{} with its scenario group, source and split, number of evaluation units, and scored size.

\begin{table}[htb!]
  \centering
  \caption{\Bench{} Chinese Mandarin components (public v1). Utterances and hours count scored utterances only; Chinese Mandarin model scores in this report are evaluated on 286,237 scored utterances (42,281 in SpeechIO), while public v1 adds 18 SpeechIO utterances (286,255 total). Access terms and processing details for each corpus are given in the repository.}
  \label{tab:openvn-comp-zh}
  \footnotesize
  \renewcommand{\arraystretch}{0.88}
  \begin{tabular}{@{}ll r>{\raggedright\arraybackslash}p{0.27\linewidth}rr@{}}
    \toprule
    Group & Component & Units & Source, split & Utterances & Hours \\
    \midrule
    Read & AISHELL-1 & 1 & OpenSLR SLR33, test & 7,176 & 10.03 \\
     & THCHS-30 & 1 & OpenSLR SLR18, test & 2,495 & 6.31 \\
     & FLEURS & 1 & google/fleurs, test (cmn\_hans\_cn) & 945 & 3.07 \\
    \addlinespace
    Conversation & WenetSpeech TEST\_NET & 1 & WenetSpeech 1.0 & 24,774 & 23.06 \\
     & WenetSpeech TEST\_MEETING & 1 & WenetSpeech 1.0 & 8,370 & 15.18 \\
     & MagicData-RAMC & 1 & OpenSLR SLR123, test & 23,012 & 17.06 \\
     & AliMeeting near & 1 & OpenSLR SLR119, Test & 16,358 & 12.46 \\
     & AliMeeting far & 1 & OpenSLR SLR119, Test & 16,358 & 12.46 \\
     & AISHELL-4 & 1 & OpenSLR SLR111, test & 10,541 & 12.10 \\
     & AISHELL-5 Eval1 near & 1 & OpenSLR SLR159, Eval1 & 4,052 & 3.31 \\
     & AISHELL-5 Eval1 far & 1 & OpenSLR SLR159, Eval1 & 4,052 & 3.31 \\
    \addlinespace
    Accent & Mandarin Heavy Accent & 1 & MagicHub, all & 36,509 & 24.94 \\
    \addlinespace
    Domain-specific & SpeechIO & 26 & yuekai/speechio\_test, ZH00001-ZH00026 & 42,299 & 64.18 \\
     & GigaSpeechBench domain & 12 & speechcolab/GigaSpeechBench, 12 domain sets & 50,584 & 117.71 \\
    \addlinespace
    Code-switching & CS-Dialogue & 1 & BAAI/CS-Dialogue, test (short utterances) & 6,257 & 16.64 \\
     & TALCS & 1 & TAL\_CSASR (csukuangfj/tal\_csasr), test & 15,000 & 23.62 \\
     & ASCEND & 1 & CAiRE/ASCEND, test & 1,304 & 0.92 \\
    \addlinespace
    Child \& senior & ChildTalk & 1 & yujie-ovo/ChildTalk, test, short utterances of the Chinese Mandarin group & 5,977 & 5.64 \\
     & ChildMandarin & 1 & BAAI/ChildMandarin, test & 4,152 & 4.06 \\
     & SeniorTalk & 1 & BAAI/SeniorTalk, test dialogues & 6,040 & 3.95 \\
    \midrule
    \textbf{Total} & 20 components & 56 & & 286,255 & 380.0 \\
    \bottomrule
  \end{tabular}
\end{table}

\begin{table}[htb!]
  \centering
  \caption{\Bench{} English components (public v1). Utterances and hours count scored utterances only (individual component durations sum to 865.51\,h; the unrounded total is 865.56\,h). Access terms and processing details for each corpus are given in the repository.}
  \label{tab:openvn-comp-en}
  \footnotesize
  \renewcommand{\arraystretch}{0.88}
  \begin{tabular}{@{}ll r>{\raggedright\arraybackslash}p{0.27\linewidth}rr@{}}
    \toprule
    Group & Component & Units & Source, split & Utterances & Hours \\
    \midrule
    Read & LibriSpeech test-clean & 1 & hf-audio/open-asr-leaderboard & 2,620 & 5.40 \\
     & LibriSpeech test-other & 1 & hf-audio/open-asr-leaderboard & 2,939 & 5.34 \\
     & FLEURS & 1 & google/fleurs, test (en\_us) & 647 & 1.77 \\
    \addlinespace
    Conversation & Rev16 & 1 & distil-whisper/rev16, whisper\_subset (16 episodes) & 16 & 16.16 \\
     & AppTek Call-Center Dialogues & 1 & apptek-com/apptek\_callcenter\_dialogues, diarization config & 873 & 151.07 \\
     & EdAcc & 1 & EdAcc v1.0 (Edinburgh DataShare), test & 40 & 17.52 \\
     & AMI IHM & 1 & edinburghcstr/ami, ihm test & 11,641 & 8.54 \\
     & AMI SDM & 1 & edinburghcstr/ami, sdm test & 11,641 & 8.54 \\
     & CHiME-6 close-talk & 1 & OpenSLR SLR150, eval (S01, S21) & 9,308 & 5.21 \\
     & MMCSG close (wearer) & 1 & Meta MMCSG, eval & 3,234 & 5.14 \\
     & MMCSG far (partner) & 1 & Meta MMCSG, eval & 3,150 & 4.54 \\
    \addlinespace
    Accent & AfriSpeech-Dialog general & 1 & intronhealth/afrispeech-dialog, all general conversations & 29 & 4.93 \\
     & Svarah & 1 & ai4bharat/Svarah, test & 6,656 & 9.61 \\
     & ICNALE SM & 11 & ICNALE SM 2.1, all, 11 regions & 4,399 & 73.30 \\
     & CORAAL & 8 & bezzam/coraal, 8 sites & 271 & 160.94 \\
     & GigaSpeechBench accents & 6 & speechcolab/GigaSpeechBench, 6 locale sets & 49,869 & 62.68 \\
    \addlinespace
    Domain-specific & Earnings-21 & 1 & hf-audio/asr-leaderboard-longform & 44 & 39.26 \\
     & NPTEL2020 pure & 1 & AI4Bharat NPTEL2020, pure set & 998 & 2.17 \\
     & AfriSpeech-Dialog medical & 1 & intronhealth/afrispeech-dialog, all medical conversations & 20 & 2.07 \\
     & GigaSpeechBench domain & 12 & speechcolab/GigaSpeechBench, 12 domain sets & 71,135 & 126.76 \\
    \addlinespace
    Open ASR & AMI-Cleaned & 1 & hf-audio/open-asr-leaderboard & 7,719 & 7.98 \\
     & Earnings22-Cleaned-AA & 1 & ArtificialAnalysis/Earnings22-Cleaned-AA & 6 & 1.92 \\
     & GigaSpeech-Cleaned & 1 & hf-audio/open-asr-leaderboard & 18,760 & 35.14 \\
     & SPGISpeech & 1 & hf-audio/open-asr-leaderboard & 39,341 & 100.00 \\
     & Voice Arena Monsoon en-IN & 1 & VoiceArena/MonsoonASR-Open-ASR-leaderboard-en-IN, test & 2,102 & 5.62 \\
     & VoxPopuli-Cleaned-AA & 1 & hf-audio/open-asr-leaderboard & 628 & 1.98 \\
     & URGENT 2024 noisy & 1 & urgent-challenge/urgent2024\_official, test\_nonblind noisy & 1,000 & 1.92 \\
    \midrule
    \textbf{Total} & 27 components & 60 & & 249,086 & 865.6 \\
    \bottomrule
  \end{tabular}
\end{table}

\paragraph{Components and evaluation units.} A component may aggregate multiple evaluation units via an unweighted arithmetic mean: in English, ICNALE (11 regions), CORAAL (8 sites), GigaSpeechBench accents (6 locales), and GigaSpeechBench domains (12 domains); in Chinese Mandarin, SpeechIO (26 subsets, \texttt{ZH00001}--\texttt{ZH00026}) and GigaSpeechBench domains (12 domains). This yields 27 English components (60 units) and 20 Chinese Mandarin components (56 units), totaling 47 components and 116 units.

\paragraph{Special processing.} Most components follow their upstream definitions. The eight corpora below use custom segmentation, alignment, or reference cleaning, so their scores are not directly comparable with numbers reported under the publishers' original protocols:
\begin{itemize}
  \item \textbf{AppTek Call-Center Dialogues} (EN, 873 calls, 151.1\,h): Each call is decoded as one long recording using the published two-speaker mono mix. The reference interleaves both speakers' words in time order using original words ordered by word-level timestamps from forced alignment with Qwen3-ForcedAligner-0.6B on each speaker's channel; partial-word markers (\texttt{\textasciitilde}) are removed, and the publisher's word-mapping table is not used (upstream evaluates channels separately after Silero VAD segmentation).
  \item \textbf{MMCSG} (EN, close 3,234 scored segs / 5.14\,h; far 3,150 scored segs / 4.54\,h; 3,398 / 3,264 before empty-reference removal): No official segmentation exists. Segments are built per speaker from official word timestamps by merging gaps $\le$1.0\,s, recursively splitting segments $>$30\,s at their largest gap, adding 0.15\,s margins, and dropping segments $<$0.1\,s. Audio uses channel 0 of the 7-microphone glasses array resampled from 48 to 16\,kHz; \emph{close} is the wearer and \emph{far} is the conversation partner.
  \item \textbf{EdAcc} (EN, 40 recordings, 17.5\,h): Whole v1.0 recordings are trimmed after the last introductory read passage marked as unscored in the v1.0 protocol; remaining \texttt{.stm} segments are concatenated in time order with Kaldi special tokens removed and decoded as long-form audio (upstream evaluates segmented utterances).
  \item \textbf{AfriSpeech-Dialog} (EN, general 29 / 4.93\,h; medical 20 / 2.07\,h): No official split exists; all 49 conversations serve as test data split by domain and decoded as whole recordings, stripping only speaker tags and timestamps.
  \item \textbf{CHiME-6 close-talk} (EN, 9,308 scored segs / 5.21\,h): Official S01 and S21 segments using each speaker's binaural-averaged close-talk microphone. Of the 11,027 official segments, 1,127 are not used: 1,069 with no words outside brackets (e.g., \texttt{[laughs]}) and 70 of speaker P48 after 8,400\,s in S21, where the close-talk microphone drops out ($-89.5$\,dB); 12 fall in both. Of the remaining 9,900 (5.34\,h), 590 whose reference is empty after normalization (e.g., \texttt{Mhm.}) and 2 shorter than 50\,ms are not scored.
  \item \textbf{AISHELL-5 Eval1} (ZH, far and near, 4,052 segs / 3.31\,h each): Across 18 in-car sessions, far-field channel \texttt{DX01C01} and per-speaker headset intervals are paired one-to-one by session, speaker, timestamps (3 decimals), and text; 62 unpaired intervals are excluded.
  \item \textbf{WenetSpeech TEST\_NET} (ZH, 24,774 segs, 23.1\,h): 30 references shifted by one line in three consecutive spans are corrected using the public upstream fix (\texttt{wenet-e2e/WenetSpeech\#63}). TEST\_MEETING is unchanged.
  \item \textbf{Earnings22-Cleaned-AA} (EN, 6 calls, 1.92\,h): The 341 published chunks are concatenated back into 6 full calls and decoded as long-form audio against the Artificial Analysis manually corrected full-call transcripts.
\end{itemize}

\paragraph{Standard corpus cleaning and as-published sets.} \Cref{tab:openvn-cleaning} summarizes the lighter cleaning applied to corpora that otherwise retain upstream segmentation. The following components are used strictly as published: LibriSpeech test-clean and test-other, FLEURS (EN and ZH), SPGISpeech, AMI-Cleaned, GigaSpeech-Cleaned, VoxPopuli-Cleaned-AA, Voice Arena Monsoon en-IN, Earnings-21, WenetSpeech TEST\_MEETING, ChildMandarin, ASCEND, and TALCS.

\begin{table}[htb!]
  \centering
  \caption{Summary of corpus-level cleaning for \Bench{} components that retain upstream segmentation.}
  \label{tab:openvn-cleaning}
  \footnotesize
  \renewcommand{\arraystretch}{0.88}
  \begin{tabular}{@{}p{0.30\linewidth}p{0.66\linewidth}@{}}
    \toprule
    Component & Cleaning / preparation rule \\
    \midrule
    AMI ihm / sdm (EN) & Official segments paired across ihm and sdm by meeting, speaker, and timestamps; drop empty texts and segments $<$0.1\,s in either view. \\
    ICNALE SM (EN, 11 regions) & All recordings used as test, paired by \texttt{SM\_<region>\_<task>\_<student>} (1 unmatched audio dropped); MP3 resampled to 16\,kHz. \\
    Svarah (EN) & As published, plus missing spaces inserted after commas/semicolons on 5 lines. \\
    NPTEL2020 pure (EN) & Manually corrected transcripts; 2 segments empty after correction dropped (998 kept). \\
    GigaSpeechBench (EN/ZH) & Official segment protocol ($>$0.5\,s); strip \texttt{[...]}, \texttt{<...>}, parenthetical notes $\le$30 chars, and filler prefix \texttt{\#}. \\
    URGENT 2024 noisy (EN) & Matches Open ASR preparation: strip parenthesis characters while retaining enclosed text. \\
    CORAAL (8 sites), Rev16 (EN) & Whole long-form recordings; 44.1\,kHz WAV/MP3 resampled to 16\,kHz. \\
    AISHELL-4 (ZH) & Channel 0; strip control tags (\texttt{<sil>}, \texttt{<\%>}, \texttt{<->}, etc.) and overlap mark \texttt{\&}; 31 resulting empty intervals dropped. \\
    AliMeeting near / far (ZH) & Official intervals paired across near and far (channel 0) by meeting, speaker, timestamps, and identical text. \\
    MagicData-RAMC (ZH) & Official segments; drop event-only lines, remove trailing \texttt{[+]}, replace remaining tags with spaces. \\
    Mandarin Heavy Accent (ZH) & Official segments on speaker's own channel; drop non-speech speaker \texttt{0}. \\
    SeniorTalk (ZH) & Publisher's utterance rules on test dialogs: drop noise lines, lines with \texttt{[+]} or brackets, and segments $<$0.1\,s. \\
    ChildTalk (ZH) & Chinese Mandarin dialect test utterances only (5,977); strip structural tags (\texttt{<UNK/>}, \texttt{<LAUGH>}, etc.) and prefix \texttt{\#}. \\
    CS-Dialogue (ZH) & Official utterances; strip event tags (\texttt{<FIL/>}, \texttt{<SPK/>}, \texttt{<NON/>}, \texttt{<NPS/>}) and \texttt{**}. \\
    AISHELL-1, THCHS-30 (ZH) & Official Lhotse recipe (full-width letters to half-width, uppercase, remove word spaces); THCHS-30 also removes stray \texttt{" l ="} in 12 files. \\
    SpeechIO (ZH, 26 subsets) & \texttt{ZH00001}--\texttt{ZH00026} used as published (\texttt{ZH00000} excluded). \\
    \bottomrule
  \end{tabular}
\end{table}


\begin{thebibliography}{108}
\providecommand{\natexlab}[1]{#1}
\providecommand{\url}[1]{\texttt{#1}}
\expandafter\ifx\csname urlstyle\endcsname\relax
  \providecommand{\doi}[1]{doi: #1}\else
  \providecommand{\doi}{doi: \begingroup \urlstyle{rm}\Url}\fi

\bibitem[Yao et~al.(2024)Yao, Guo, Yang, Kang, Kuang, Yang, Jin, Lin, and
  Povey]{yao2024zipformer}
Zengwei Yao, Liyong Guo, Xiaoyu Yang, Wei Kang, Fangjun Kuang, Yifan Yang,
  Zengrui Jin, Long Lin, and Daniel Povey.
\newblock Zipformer: A faster and better encoder for automatic speech
  recognition.
\newblock In \emph{International Conference on Learning Representations}, 2024.
\newblock arXiv:2310.11230.

\bibitem[{Cactus Compute}(2026)]{cactus2026whistle}
{Cactus Compute}.
\newblock Whistle model card.
\newblock \url{https://huggingface.co/Cactus-Compute/whistle}, 2026.

\bibitem[Gulati et~al.(2020)Gulati, Qin, Chiu, Parmar, Zhang, Yu, Han, Wang,
  Zhang, Wu, and Pang]{gulati2020conformer}
Anmol Gulati, James Qin, Chung-Cheng Chiu, Niki Parmar, Yu~Zhang, Jiahui Yu,
  Wei Han, Shibo Wang, Zhengdong Zhang, Yonghui Wu, and Ruoming Pang.
\newblock Conformer: Convolution-augmented transformer for speech recognition.
\newblock In \emph{Proc. Interspeech}, 2020.
\newblock arXiv:2005.08100.

\bibitem[Kim et~al.(2022)Kim, Gholami, Shaw, Lee, Mangalam, Malik, Mahoney, and
  Keutzer]{kim2022squeezeformer}
Sehoon Kim, Amir Gholami, Albert Shaw, Nicholas Lee, Karttikeya Mangalam,
  Jitendra Malik, Michael~W. Mahoney, and Kurt Keutzer.
\newblock Squeezeformer: An efficient transformer for automatic speech
  recognition.
\newblock In \emph{Advances in Neural Information Processing Systems}, 2022.
\newblock arXiv:2206.00888.

\bibitem[Rekesh et~al.(2023)Rekesh, Koluguri, Kriman, Majumdar, Noroozi, Huang,
  Hrinchuk, Puvvada, Kumar, Balam, and Ginsburg]{rekesh2023fastconformer}
Dima Rekesh, Nithin~Rao Koluguri, Samuel Kriman, Somshubra Majumdar, Vahid
  Noroozi, He~Huang, Oleksii Hrinchuk, Krishna Puvvada, Ankur Kumar, Jagadeesh
  Balam, and Boris Ginsburg.
\newblock Fast conformer with linearly scalable attention for efficient speech
  recognition.
\newblock In \emph{Proc. IEEE ASRU}, 2023.
\newblock arXiv:2305.05084.

\bibitem[Jeffries et~al.(2024)Jeffries, King, Kudlur, Nicholson, Wang, and
  Warden]{jeffries2024moonshine}
Nat Jeffries, Evan King, Manjunath Kudlur, Guy Nicholson, James Wang, and Pete
  Warden.
\newblock Moonshine: Speech recognition for live transcription and voice
  commands.
\newblock \emph{arXiv preprint arXiv:2410.15608}, 2024.

\bibitem[He et~al.(2019)He, Sainath, Prabhavalkar, McGraw, Alvarez, Zhao,
  Rybach, Kannan, Wu, Pang, Liang, Bhatia, Shangguan, Li, Pundak, Sim, Bagby,
  Chang, Rao, and Gruenstein]{he2019streaming}
Yanzhang He, Tara~N. Sainath, Rohit Prabhavalkar, Ian McGraw, Raziel Alvarez,
  Ding Zhao, David Rybach, Anjuli Kannan, Yonghui Wu, Ruoming Pang, Qiao Liang,
  Deepti Bhatia, Yuan Shangguan, Bo~Li, Golan Pundak, Khe~Chai Sim, Tom Bagby,
  Shuo-yiin Chang, Kanishka Rao, and Alexander Gruenstein.
\newblock Streaming end-to-end speech recognition for mobile devices.
\newblock In \emph{Proc. IEEE ICASSP}, 2019.
\newblock arXiv:1811.06621.

\bibitem[{k2-fsa}(2026)]{sherpaonnx}
{k2-fsa}.
\newblock sherpa-onnx.
\newblock \url{https://github.com/k2-fsa/sherpa-onnx}, 2026.
\newblock Version 2.0.2 used in this report.

\bibitem[{FUTO}(2026)]{asr4all}
{FUTO}.
\newblock {asr4all} speech recognition model cards.
\newblock \url{https://huggingface.co/futo-org}, 2026.

\bibitem[Radford et~al.(2023)Radford, Kim, Xu, Brockman, McLeavey, and
  Sutskever]{radford2023whisper}
Alec Radford, Jong~Wook Kim, Tao Xu, Greg Brockman, Christine McLeavey, and
  Ilya Sutskever.
\newblock Robust speech recognition via large-scale weak supervision.
\newblock In \emph{International Conference on Machine Learning}, 2023.
\newblock arXiv:2212.04356.

\bibitem[Gao et~al.(2022)Gao, Zhang, McLoughlin, and Yan]{gao2022paraformer}
Zhifu Gao, Shiliang Zhang, Ian McLoughlin, and Zhijie Yan.
\newblock Paraformer: Fast and accurate parallel transformer for
  non-autoregressive end-to-end speech recognition.
\newblock In \emph{Proc. Interspeech}, 2022.
\newblock arXiv:2206.08317.

\bibitem[An et~al.(2024)]{funaudiollm2024}
Keyu An et~al.
\newblock {FunAudioLLM}: Voice understanding and generation foundation models
  for natural interaction between humans and {LLMs}.
\newblock \emph{arXiv preprint arXiv:2407.04051}, 2024.
\newblock SpeechTeam, Tongyi Lab.

\bibitem[Peng et~al.(2024)Peng, Sudo, Shakeel, and Watanabe]{peng2024owsmctc}
Yifan Peng, Yui Sudo, Muhammad Shakeel, and Shinji Watanabe.
\newblock {OWSM-CTC}: An open encoder-only speech foundation model for speech
  recognition, translation, and language identification.
\newblock In \emph{Proc. ACL}, 2024.
\newblock arXiv:2402.12654.

\bibitem[Xu et~al.(2023)Xu, Jia, Majumdar, Huang, Watanabe, and
  Ginsburg]{xu2023tdt}
Hainan Xu, Fei Jia, Somshubra Majumdar, He~Huang, Shinji Watanabe, and Boris
  Ginsburg.
\newblock Efficient sequence transduction by jointly predicting tokens and
  durations.
\newblock In \emph{International Conference on Machine Learning}, 2023.
\newblock arXiv:2304.06795.

\bibitem[Sekoyan et~al.(2025)Sekoyan, Koluguri, Tadevosyan, Zelasko, Bartley,
  Karpov, Balam, and Ginsburg]{sekoyan2025canary}
Monica Sekoyan, Nithin~Rao Koluguri, Nune Tadevosyan, Piotr Zelasko, Travis
  Bartley, Nikolay Karpov, Jagadeesh Balam, and Boris Ginsburg.
\newblock {Canary-1B-v2} \& {Parakeet-TDT-0.6B-v3}: Efficient and
  high-performance models for multilingual {ASR} and {AST}.
\newblock \emph{arXiv preprint arXiv:2509.14128}, 2025.

\bibitem[{NVIDIA}(2025{\natexlab{a}})]{nvidia2025nemotron}
{NVIDIA}.
\newblock {Nemotron Speech Streaming EN 0.6B} model card.
\newblock
  \url{https://huggingface.co/nvidia/nemotron-speech-streaming-en-0.6b},
  2025{\natexlab{a}}.

\bibitem[Shi et~al.(2026)Shi, Wang, Guo, Wang, Zhang, Zhang, Guo, Hao, Xi,
  Yang, Xu, Zhou, and Lin]{shi2026qwen3asr}
Xian Shi, Xiong Wang, Zhifang Guo, Yongqi Wang, Pei Zhang, Xinyu Zhang, Zishan
  Guo, Hongkun Hao, Yu~Xi, Baosong Yang, Jin Xu, Jingren Zhou, and Junyang Lin.
\newblock {Qwen3-ASR} technical report.
\newblock \emph{arXiv preprint arXiv:2601.21337}, 2026.

\bibitem[Xu et~al.(2025)Xu, Guo, Hu, Chu, Wang, He, Wang, Shi, He, Zhu, Lv,
  Wang, Guo, Wang, Ma, Zhang, Zhang, Hao, Guo, Yang, Zhang, Ma, Wei, Bai, Chen,
  Liu, Wang, Yang, Liu, Ren, Zheng, Men, Zhou, Yu, Yang, Yu, Zhou, and
  Lin]{xu2025qwen3omni}
Jin Xu, Zhifang Guo, Hangrui Hu, Yunfei Chu, Xiong Wang, Jinzheng He, Yuxuan
  Wang, Xian Shi, Ting He, Xinfa Zhu, Yuanjun Lv, Yongqi Wang, Dake Guo,
  He~Wang, Linhan Ma, Pei Zhang, Xinyu Zhang, Hongkun Hao, Zishan Guo, Baosong
  Yang, Bin Zhang, Ziyang Ma, Xipin Wei, Shuai Bai, Keqin Chen, Xuejing Liu,
  Peng Wang, Mingkun Yang, Dayiheng Liu, Xingzhang Ren, Bo~Zheng, Rui Men, Fan
  Zhou, Bowen Yu, Jianxin Yang, Le~Yu, Jingren Zhou, and Junyang Lin.
\newblock {Qwen3-Omni} technical report.
\newblock \emph{arXiv preprint arXiv:2509.17765}, 2025.

\bibitem[Xu et~al.(2026)Xu, Jia, Huang, Chen, Li, Liu, Xie, Tang, and
  Hu]{xu2026fireredasr2s}
Kaituo Xu, Yan Jia, Kai Huang, Junjie Chen, Wenpeng Li, Kun Liu, Feng-Long Xie,
  Xu~Tang, and Yao Hu.
\newblock {FireRedASR2S}: A state-of-the-art industrial-grade all-in-one
  automatic speech recognition system.
\newblock \emph{arXiv preprint arXiv:2603.10420}, 2026.

\bibitem[{NVIDIA}(2025{\natexlab{b}})]{nvidia2025canaryqwen}
{NVIDIA}.
\newblock {Canary-Qwen-2.5B} model card.
\newblock \url{https://huggingface.co/nvidia/canary-qwen-2.5b},
  2025{\natexlab{b}}.

\bibitem[Saon et~al.(2025)Saon, Dekel, Brooks, Nagano, Daniels, Satt, Mittal,
  Kingsbury, Haws, Morais, Kurata, Aronowitz, Ibrahim, Kuo, Soule, Lastras,
  Suzuki, Hoory, Thomas, Novitasari, Fukuda, Sunder, Cui, and
  Kons]{saon2025granite}
George Saon, Avihu Dekel, Alexander Brooks, Tohru Nagano, Abraham Daniels,
  Aharon Satt, Ashish Mittal, Brian Kingsbury, David Haws, Edmilson Morais,
  Gakuto Kurata, Hagai Aronowitz, Ibrahim Ibrahim, Jeff Kuo, Kate Soule, Luis
  Lastras, Masayuki Suzuki, Ron Hoory, Samuel Thomas, Sashi Novitasari, Takashi
  Fukuda, Vishal Sunder, Xiaodong Cui, and Zvi Kons.
\newblock {Granite-Speech}: Open-source speech-aware {LLMs} with strong
  {English} {ASR} capabilities.
\newblock In \emph{IEEE Automatic Speech Recognition and Understanding Workshop
  (ASRU)}, 2025.
\newblock \doi{10.1109/asru65441.2025.11434651}.
\newblock arXiv:2505.08699.

\bibitem[{Cohere Labs}(2026)]{cohere2026transcribe}
{Cohere Labs}.
\newblock {Cohere Transcribe} model card.
\newblock \url{https://huggingface.co/CohereLabs/cohere-transcribe-03-2026},
  2026.

\bibitem[Liu et~al.(2025)]{mistral2025voxtral}
Alexander~H. Liu et~al.
\newblock Voxtral.
\newblock \emph{arXiv preprint arXiv:2507.13264}, 2025.
\newblock Mistral AI.

\bibitem[Huang et~al.(2026)Huang, He, Duan, Li, Cheng, and
  Duan]{confucius4r2t2}
Daniel Huang, Qi~He, Shaoxiong Duan, Yingjie Li, Qiao Cheng, and Yitao Duan.
\newblock {Confucius4-R2T2}: A stable-prefix streaming {ASR} model for real
  real-time transcription.
\newblock \emph{arXiv preprint arXiv:2611.06043}, 2026.

\bibitem[{X-Square Robot}(2026)]{x2streaming2026}
{X-Square Robot}.
\newblock {X2Streaming-ASR-4B-1009} model card.
\newblock \url{https://huggingface.co/x-square-robot/X2Streaming-ASR-4B-1009},
  2026.

\bibitem[Srivastav et~al.(2026)Srivastav, Zheng, Bezzam, Le~Bihan, Koluguri,
  {\.Z}elasko, Majumdar, Moumen, and Gandhi]{openasrleaderboard}
Vaibhav Srivastav, Steven Zheng, Eric Bezzam, Eustache Le~Bihan, Nithin~Rao
  Koluguri, Piotr {\.Z}elasko, Somshubra Majumdar, Adel Moumen, and Sanchit
  Gandhi.
\newblock Open {ASR} leaderboard: Towards reproducible and transparent
  multilingual and long-form speech recognition evaluation.
\newblock In \emph{Interspeech}, 2026.
\newblock \doi{10.21437/interspeech.2026-1902}.
\newblock arXiv:2510.06961;
  \url{https://huggingface.co/spaces/hf-audio/open_asr_leaderboard}, benchmark
  revision c4696193.

\bibitem[{SpeechColab}(2021)]{speechio}
{SpeechColab}.
\newblock {SpeechIO} {TIOBE}: {Chinese} {ASR} benchmark and leaderboard.
\newblock \url{https://github.com/SpeechColab/Leaderboard}, 2021.

\bibitem[Panayotov et~al.(2015)Panayotov, Chen, Povey, and
  Khudanpur]{panayotov2015librispeech}
Vassil Panayotov, Guoguo Chen, Daniel Povey, and Sanjeev Khudanpur.
\newblock {LibriSpeech}: An {ASR} corpus based on public domain audio books.
\newblock In \emph{Proc. IEEE ICASSP}, 2015.

\bibitem[Bu et~al.(2017)Bu, Du, Na, Wu, and Zheng]{bu2017aishell}
Hui Bu, Jiayu Du, Xingyu Na, Bengu Wu, and Hao Zheng.
\newblock {AISHELL-1}: An open-source {Mandarin} speech corpus and a speech
  recognition baseline.
\newblock In \emph{Proc. O-COCOSDA}, 2017.

\bibitem[Conneau et~al.(2023)Conneau, Ma, Khanuja, Zhang, Axelrod, Dalmia,
  Riesa, Rivera, and Bapna]{conneau2023fleurs}
Alexis Conneau, Min Ma, Simran Khanuja, Yu~Zhang, Vera Axelrod, Siddharth
  Dalmia, Jason Riesa, Clara Rivera, and Ankur Bapna.
\newblock {FLEURS}: Few-shot learning evaluation of universal representations
  of speech.
\newblock In \emph{Proc. IEEE SLT}, 2023.
\newblock arXiv:2205.12446.

\bibitem[Kuang et~al.(2022)Kuang, Guo, Kang, Lin, Luo, Yao, and
  Povey]{kuang2022pruned}
Fangjun Kuang, Liyong Guo, Wei Kang, Long Lin, Mingshuang Luo, Zengwei Yao, and
  Daniel Povey.
\newblock Pruned {RNN-T} for fast, memory-efficient {ASR} training.
\newblock In \emph{Proc. Interspeech}, 2022.
\newblock arXiv:2206.13236.

\bibitem[Wortsman et~al.(2022)Wortsman, Ilharco, Gadre, Roelofs, Gontijo-Lopes,
  Morcos, Namkoong, Farhadi, Carmon, Kornblith, and Schmidt]{wortsman2022soups}
Mitchell Wortsman, Gabriel Ilharco, Samir~Yitzhak Gadre, Rebecca Roelofs,
  Raphael Gontijo-Lopes, Ari~S. Morcos, Hongseok Namkoong, Ali Farhadi, Yair
  Carmon, Simon Kornblith, and Ludwig Schmidt.
\newblock Model soups: Averaging weights of multiple fine-tuned models improves
  accuracy without increasing inference time.
\newblock In \emph{International Conference on Machine Learning}, 2022.
\newblock arXiv:2203.05482.

\bibitem[Wang and Zhang(2015)]{wang2015thchs30}
Dong Wang and Xuewei Zhang.
\newblock {THCHS-30}: A free {Chinese} speech corpus.
\newblock \emph{arXiv preprint arXiv:1512.01882}, 2015.

\bibitem[Zhang et~al.(2022)Zhang, Lv, Guo, Shao, Yang, Xie, Xu, Bu, Chen, Zeng,
  Wu, and Peng]{zhang2022wenetspeech}
Binbin Zhang, Hang Lv, Pengcheng Guo, Qijie Shao, Chao Yang, Lei Xie, Xin Xu,
  Hui Bu, Xiaoyu Chen, Chenchen Zeng, Di~Wu, and Zhendong Peng.
\newblock {WenetSpeech}: A 10000+ hours multi-domain {Mandarin} corpus for
  speech recognition.
\newblock In \emph{Proc. IEEE ICASSP}, 2022.
\newblock arXiv:2110.03370.

\bibitem[Yang et~al.(2022)Yang, Chen, Luo, Yang, Ye, Cheng, Xu, Jin, Zhang,
  Zhang, Xie, and Yan]{yang2022magicdataramc}
Zehui Yang, Yifan Chen, Lei Luo, Runyan Yang, Lingxuan Ye, Gaofeng Cheng,
  Ji~Xu, Yaohui Jin, Qingqing Zhang, Pengyuan Zhang, Lei Xie, and Yonghong Yan.
\newblock Open source {MagicData-RAMC}: A rich annotated {Mandarin}
  conversational ({RAMC}) speech dataset.
\newblock In \emph{Proc. Interspeech}, 2022.
\newblock arXiv:2203.16844.

\bibitem[Yu et~al.(2022)Yu, Zhang, Fu, Xie, Zheng, Du, Huang, Guo, Yan, Ma, Xu,
  and Bu]{yu2022m2met}
Fan Yu, Shiliang Zhang, Yihui Fu, Lei Xie, Siqi Zheng, Zhihao Du, Weilong
  Huang, Pengcheng Guo, Zhijie Yan, Bin Ma, Xin Xu, and Hui Bu.
\newblock {M2MeT}: The {ICASSP} 2022 multi-channel multi-party meeting
  transcription challenge.
\newblock In \emph{Proc. IEEE ICASSP}, 2022.

\bibitem[Fu et~al.(2021)Fu, Cheng, Lv, Jv, Kong, Chen, Hu, Xie, Wu, Bu, Xu, Du,
  and Chen]{fu2021aishell4}
Yihui Fu, Luyao Cheng, Shubo Lv, Yukai Jv, Yuxiang Kong, Zhuo Chen, Yanxin Hu,
  Lei Xie, Jian Wu, Hui Bu, Xin Xu, Jun Du, and Jingdong Chen.
\newblock {AISHELL-4}: An open source dataset for speech enhancement,
  separation, recognition and speaker diarization in conference scenario.
\newblock In \emph{Proc. Interspeech}, 2021.
\newblock arXiv:2104.03603.

\bibitem[Dai et~al.(2025)Dai, Wang, Li, Zhang, Wang, Xie, Xu, Guo, Zhang, Bu,
  and Chen]{dai2025aishell5}
Yuhang Dai, He~Wang, Xingchen Li, Zihan Zhang, Shuiyuan Wang, Lei Xie, Xin Xu,
  Hongxiao Guo, Shaoji Zhang, Hui Bu, and Wei Chen.
\newblock {AISHELL-5}: The first open-source in-car multi-channel multi-speaker
  speech dataset for automatic speech diarization and recognition.
\newblock In \emph{Interspeech}, 2025.
\newblock \doi{10.21437/interspeech.2025-1886}.
\newblock arXiv:2505.23036.

\bibitem[{MagicHub}(2022)]{magichub2022heavyaccent}
{MagicHub}.
\newblock Mandarin heavy accent conversational speech corpus.
\newblock
  \url{https://magichub.com/datasets/mandarin-heavy-accent-conversational-speech-corpus/},
  2022.

\bibitem[Tu et~al.(2026)]{gigaspeechbench2026}
Yujie Tu et~al.
\newblock {GigaSpeechBench}: A real-world multilingual speech-to-text
  benchmark.
\newblock \emph{arXiv preprint arXiv:2606.28884}, 2026.
\newblock SpeechColab and X-LANCE.

\bibitem[Zhou et~al.(2025{\natexlab{a}})Zhou, Guo, Zhao, Sun, Wang, He, Kong,
  Wang, Yang, Wang, Lin, and Qin]{zhou2025csdialogue}
Jiaming Zhou, Yujie Guo, Shiwan Zhao, Haoqin Sun, Hui Wang, Jiabei He, Aobo
  Kong, Shiyao Wang, Xi~Yang, Yequan Wang, Yonghua Lin, and Yong Qin.
\newblock {CS-Dialogue}: A 104-hour dataset of spontaneous {Mandarin}-{English}
  code-switching dialogues for speech recognition.
\newblock \emph{arXiv preprint arXiv:2502.18913}, 2025{\natexlab{a}}.

\bibitem[Li et~al.(2022)Li, Deng, Wang, Wang, Gong, Chen, and Bai]{li2022talcs}
Chengfei Li, Shuhao Deng, Yaoping Wang, Guangjing Wang, Yaguang Gong, Changbin
  Chen, and Jinfeng Bai.
\newblock {TALCS}: An open-source {Mandarin}-{English} code-switching corpus
  and a speech recognition baseline.
\newblock In \emph{Proc. Interspeech}, 2022.

\bibitem[Lovenia et~al.(2022)Lovenia, Cahyawijaya, Winata, Xu, Xu, Liu,
  Frieske, Yu, Dai, Barezi, Chen, Ma, Shi, and Fung]{lovenia2022ascend}
Holy Lovenia, Samuel Cahyawijaya, Genta Winata, Peng Xu, Yan Xu, Zihan Liu,
  Rita Frieske, Tiezheng Yu, Wenliang Dai, Elham~J. Barezi, Qifeng Chen,
  Xiaojuan Ma, Bertram Shi, and Pascale Fung.
\newblock {ASCEND}: A spontaneous {Chinese}-{English} dataset for
  code-switching in multi-turn conversation.
\newblock In \emph{Proc. LREC}, 2022.

\bibitem[Zhou et~al.(2026)Zhou, Guo, Zhao, Lu, Wang, Sun, Wang, and
  Qin]{zhou2026childtalk}
Jiaming Zhou, Yujie Guo, Shiwan Zhao, Yao Lu, Jianye Wang, Haoqin Sun, Hui
  Wang, and Yong Qin.
\newblock {ChildTalk}: A multi-dialect {Chinese} child speech corpus with
  full-length child--caregiver conversations for speech recognition.
\newblock In \emph{Findings of ACL}, 2026.

\bibitem[Zhou et~al.(2025{\natexlab{b}})Zhou, Wang, Zhao, He, Sun, Wang, Liu,
  Kong, Guo, Yang, Wang, Lin, and Qin]{zhou2025childmandarin}
Jiaming Zhou, Shiyao Wang, Shiwan Zhao, Jiabei He, Haoqin Sun, Hui Wang, Cheng
  Liu, Aobo Kong, Yujie Guo, Xi~Yang, Yequan Wang, Yonghua Lin, and Yong Qin.
\newblock {ChildMandarin}: A comprehensive {Mandarin} speech dataset for young
  children aged 3--5.
\newblock In \emph{Proc. ACL}, 2025{\natexlab{b}}.

\bibitem[Chen et~al.(2025)Chen, Wang, Wang, Chen, He, Zhou, Yang, Wang, Lin,
  and Qin]{chen2025seniortalk}
Yang Chen, Hui Wang, Shiyao Wang, Junyang Chen, Jiabei He, Jiaming Zhou,
  Xi~Yang, Yequan Wang, Yonghua Lin, and Yong Qin.
\newblock {SeniorTalk}: A {Chinese} conversation dataset with rich annotations
  for super-aged seniors.
\newblock In \emph{Advances in Neural Information Processing Systems}, 2025.

\bibitem[Beck et~al.(2026)Beck, Beranek, Moothiringote, Mann, Michel, Nguyen,
  and Tragemann]{beck2026apptek}
Eugen Beck, Sarah Beranek, Uma Moothiringote, Daniel Mann, Wilfried Michel,
  Katie Nguyen, and Taylor Tragemann.
\newblock {AppTek} call-center dialogues: A multi-accent long-form benchmark
  for {English} {ASR}.
\newblock In \emph{Interspeech}, pages 7179--7183, 2026.
\newblock \doi{10.21437/Interspeech.2026-2047}.

\bibitem[Sanabria et~al.(2023)Sanabria, Bogoychev, Markl, Carmantini, Klejch,
  and Bell]{sanabria2023edacc}
Ramon Sanabria, Nikolay Bogoychev, Nina Markl, Andrea Carmantini, Ondrej
  Klejch, and Peter Bell.
\newblock The {Edinburgh} international accents of {English} corpus: Towards
  the democratization of {English} {ASR}.
\newblock In \emph{ICASSP}, 2023.

\bibitem[Carletta et~al.(2005)Carletta, Ashby, Bourban, Flynn, Guillemot, Hain,
  Kadlec, Karaiskos, Kraaij, Kronenthal, Lathoud, Lincoln, Lisowska, McCowan,
  Post, Reidsma, and Wellner]{carletta2005ami}
Jean Carletta, Simone Ashby, Sebastien Bourban, Mike Flynn, Mael Guillemot,
  Thomas Hain, Jaroslav Kadlec, Vasilis Karaiskos, Wessel Kraaij, Melissa
  Kronenthal, Guillaume Lathoud, Mike Lincoln, Agnes Lisowska, Iain McCowan,
  Wilfried Post, Dennis Reidsma, and Pierre Wellner.
\newblock The {AMI} meeting corpus: A pre-announcement.
\newblock In \emph{Machine Learning for Multimodal Interaction (MLMI)}, pages
  28--39, 2005.

\bibitem[Watanabe et~al.(2020)Watanabe, Mandel, Barker, Vincent, Arora, Chang,
  Khudanpur, Manohar, Povey, Raj, Snyder, Subramanian, Trmal, Yair, Boeddeker,
  Ni, Fujita, Horiguchi, Kanda, Yoshioka, and Ryant]{watanabe2020chime6}
Shinji Watanabe, Michael Mandel, Jon Barker, Emmanuel Vincent, Ashish Arora,
  Xuankai Chang, Sanjeev Khudanpur, Vimal Manohar, Daniel Povey, Desh Raj,
  David Snyder, Aswin~Shanmugam Subramanian, Jan Trmal, Bar~Ben Yair, Christoph
  Boeddeker, Zhaoheng Ni, Yusuke Fujita, Shota Horiguchi, Naoyuki Kanda, Takuya
  Yoshioka, and Neville Ryant.
\newblock {CHiME-6} challenge: Tackling multispeaker speech recognition for
  unsegmented recordings.
\newblock In \emph{CHiME-6 Workshop}, 2020.

\bibitem[{\v{Z}}mol{\'\i}kov{\'a} et~al.(2024){\v{Z}}mol{\'\i}kov{\'a},
  Merello, Kalgaonkar, Lin, Moritz, Ma, Sun, Chen, Saliou, Petridis, Fuegen,
  and Mandel]{zmolikova2024mmcsg}
Kate{\v{r}}ina {\v{Z}}mol{\'\i}kov{\'a}, Simone Merello, Kaustubh Kalgaonkar,
  Ju~Lin, Niko Moritz, Pingchuan Ma, Ming Sun, Honglie Chen, Antoine Saliou,
  Stavros Petridis, Christian Fuegen, and Michael Mandel.
\newblock The {CHiME-8} {MMCSG} challenge: Multi-modal conversations in smart
  glasses.
\newblock In \emph{8th International Workshop on Speech Processing in Everyday
  Environments (CHiME 2024)}, pages 7--12, 2024.
\newblock \doi{10.21437/CHiME.2024-2}.

\bibitem[Sanni et~al.(2025)Sanni, Abdullahi, Kayande, Ayodele, Etori, Mollel,
  Yekini, Okocha, Ismaila, Omofoye, Adewale, and
  Olatunji]{sanni2025afrispeechdialog}
Mardhiyah Sanni, Tassallah Abdullahi, Devendra~Deepak Kayande, Emmanuel
  Ayodele, Naome~A. Etori, Michael~Samwel Mollel, Moshood~O. Yekini, Chibuzor
  Okocha, Lukman~Enegi Ismaila, Folafunmi Omofoye, Boluwatife~A. Adewale, and
  Tobi Olatunji.
\newblock {AfriSpeech-Dialog}: A benchmark dataset for spontaneous {English}
  conversations in healthcare and beyond.
\newblock In \emph{NAACL}, pages 8399--8417, 2025.
\newblock \doi{10.18653/v1/2025.naacl-long.426}.

\bibitem[Javed et~al.(2023)Javed, Joshi, Nagarajan, Sundaresan, Nawale, Raman,
  Bhogale, Kumar, and Khapra]{javed2023svarah}
Tahir Javed, Sakshi Joshi, Vignesh Nagarajan, Sai Sundaresan, Janki Nawale,
  Abhigyan Raman, Kaushal Bhogale, Pratyush Kumar, and Mitesh~M. Khapra.
\newblock Svarah: Evaluating {English} {ASR} systems on {Indian} accents.
\newblock In \emph{Interspeech}, pages 5087--5091, 2023.
\newblock \doi{10.21437/Interspeech.2023-2588}.

\bibitem[Ishikawa(2023)]{ishikawa2023icnale}
Shin'ichiro Ishikawa.
\newblock \emph{The {ICNALE} Guide: An Introduction to a Learner Corpus Study
  on {Asian} Learners' {L2} {English}}.
\newblock Routledge, 2023.
\newblock \doi{10.4324/9781003252528}.

\bibitem[Kendall and Farrington(2023)]{kendall2023coraal}
Tyler Kendall and Charlie Farrington.
\newblock The corpus of regional {African} {American} language.
\newblock Version 2023.06. Eugene, OR: The Online Resources for African
  American Language Project, 2023.

\bibitem[Del~Rio et~al.(2021)Del~Rio, Delworth, Westerman, Huang, Bhandari,
  Palakapilly, McNamara, Dong, Zelasko, and Jett{\'e}]{delrio2021earnings21}
Miguel Del~Rio, Natalie Delworth, Ryan Westerman, Michelle Huang, Nishchal
  Bhandari, Joseph Palakapilly, Quinten McNamara, Joshua Dong, Piotr Zelasko,
  and Miguel Jett{\'e}.
\newblock {Earnings-21}: A practical benchmark for {ASR} in the wild.
\newblock In \emph{Interspeech}, 2021.

\bibitem[{AI4Bharat}(2020)]{ai4bharat2020nptel}
{AI4Bharat}.
\newblock {NPTEL2020}: Speech2text dataset for {Indian}-{English} accent.
\newblock
  \url{https://github.com/AI4Bharat/NPTEL2020-Indian-English-Speech-Dataset},
  2020.

\bibitem[Del~Rio et~al.(2022)Del~Rio, Ha, McNamara, Miller, and
  Chandra]{delrio2022earnings22}
Miguel Del~Rio, Peter Ha, Quinten McNamara, Corey Miller, and Shipra Chandra.
\newblock {Earnings-22}: A practical benchmark for accents in the wild.
\newblock \emph{arXiv preprint arXiv:2203.15591}, 2022.

\bibitem[{Artificial Analysis}(2025)]{artificialanalysis2025asr}
{Artificial Analysis}.
\newblock {Artificial Analysis} speech-to-text benchmark ({AA-WER}).
\newblock \url{https://artificialanalysis.ai/speech-to-text}, 2025.

\bibitem[Chen et~al.(2021)Chen, Chai, Wang, Du, Zhang, Weng, Su, Povey, Trmal,
  Zhang, Jin, Khudanpur, Watanabe, Zhao, Zou, Li, Yao, Wang, You, and
  Yan]{chen2021gigaspeech}
Guoguo Chen, Shuzhou Chai, Guanbo Wang, Jiayu Du, Wei-Qiang Zhang, Chao Weng,
  Dan Su, Daniel Povey, Jan Trmal, Junbo Zhang, Mingjie Jin, Sanjeev Khudanpur,
  Shinji Watanabe, Shuaijiang Zhao, Wei Zou, Xiangang Li, Xuchen Yao, Yongqing
  Wang, Zhao You, and Zhiyong Yan.
\newblock {GigaSpeech}: An evolving, multi-domain {ASR} corpus with 10,000
  hours of transcribed audio.
\newblock In \emph{Proc. Interspeech}, 2021.
\newblock arXiv:2106.06909.

\bibitem[O'Neill et~al.(2021)O'Neill, Lavrukhin, Majumdar, Noroozi, Zhang,
  Kuchaiev, Balam, Dovzhenko, Freyberg, Shulman, Ginsburg, Watanabe, and
  Kucsko]{oneill2021spgispeech}
Patrick~K. O'Neill, Vitaly Lavrukhin, Somshubra Majumdar, Vahid Noroozi, Yuekai
  Zhang, Oleksii Kuchaiev, Jagadeesh Balam, Yuliya Dovzhenko, Keenan Freyberg,
  Michael~D. Shulman, Boris Ginsburg, Shinji Watanabe, and Georg Kucsko.
\newblock {SPGISpeech}: 5,000 hours of transcribed financial audio for fully
  formatted end-to-end speech recognition.
\newblock In \emph{Interspeech}, 2021.

\bibitem[{Voice Arena}(2026)]{voicearena2026monsoon}
{Voice Arena}.
\newblock Voice arena monsoon en-{IN} (public test).
\newblock
  \url{https://huggingface.co/datasets/VoiceArena/MonsoonASR-Open-ASR-leaderboard-en-IN},
  2026.

\bibitem[Wang et~al.(2021)Wang, Rivi{\`e}re, Lee, Wu, Talnikar, Haziza,
  Williamson, Pino, and Dupoux]{wang2021voxpopuli}
Changhan Wang, Morgane Rivi{\`e}re, Ann Lee, Anne Wu, Chaitanya Talnikar,
  Daniel Haziza, Mary Williamson, Juan Pino, and Emmanuel Dupoux.
\newblock {VoxPopuli}: A large-scale multilingual speech corpus for
  representation learning, semi-supervised learning and interpretation.
\newblock In \emph{ACL}, 2021.

\bibitem[Zhang et~al.(2024)Zhang, Scheibler, Saijo, Cornell, Li, Ni,
  Pirklbauer, Sach, Watanabe, Fingscheidt, and Qian]{zhang2024urgent}
Wangyou Zhang, Robin Scheibler, Kohei Saijo, Samuele Cornell, Chenda Li,
  Zhaoheng Ni, Jan Pirklbauer, Marvin Sach, Shinji Watanabe, Tim Fingscheidt,
  and Yanmin Qian.
\newblock {URGENT} challenge: Universality, robustness, and generalizability
  for speech enhancement.
\newblock In \emph{Interspeech}, pages 4868--4872, 2024.
\newblock \doi{10.21437/Interspeech.2024-1239}.

\bibitem[Gandhi et~al.(2022)Gandhi, von Platen, and Rush]{gandhi2022esb}
Sanchit Gandhi, Patrick von Platen, and Alexander~M. Rush.
\newblock {ESB}: A benchmark for multi-domain end-to-end speech recognition.
\newblock \emph{arXiv preprint arXiv:2210.13352}, 2022.

\bibitem[Ardila et~al.(2020)Ardila, Branson, Davis, Kohler, Meyer, Henretty,
  Morais, Saunders, Tyers, and Weber]{ardila2020commonvoice}
Rosana Ardila, Megan Branson, Kelly Davis, Michael Kohler, Josh Meyer, Michael
  Henretty, Reuben Morais, Lindsay Saunders, Francis Tyers, and Gregor Weber.
\newblock Common voice: A massively-multilingual speech corpus.
\newblock In \emph{LREC}, 2020.

\bibitem[Shi et~al.(2023)Shi, Berrebbi, Chen, Hu, Huang, Chung, Chang, Li,
  Mohamed, Lee, and Watanabe]{shi2023mlsuperb}
Jiatong Shi, Dan Berrebbi, William Chen, En-Pei Hu, Wei-Ping Huang, Ho-Lam
  Chung, Xuankai Chang, Shang-Wen Li, Abdelrahman Mohamed, Hung-yi Lee, and
  Shinji Watanabe.
\newblock {ML-SUPERB}: Multilingual speech universal performance benchmark.
\newblock In \emph{Interspeech}, 2023.

\bibitem[{NVIDIA}(2026{\natexlab{a}})]{nvidia2026nemotrontranscribe}
{NVIDIA}.
\newblock {NVIDIA-Nemotron-3.5-Transcribe-30B-A4B} model card.
\newblock
  \url{https://huggingface.co/nvidia/NVIDIA-Nemotron-3.5-Transcribe-30B-A4B},
  2026{\natexlab{a}}.

\bibitem[{IBM Granite Speech Team}(2026)]{ibm2026granite502b}
{IBM Granite Speech Team}.
\newblock {Granite} 5.0 speech.
\newblock \url{https://huggingface.co/ibm-granite/granite-speech-5.0-2b}, 2026.

\bibitem[{HojoAI}(2026)]{hojo2026asr}
{HojoAI}.
\newblock {Hojo-ASR-V1} model card.
\newblock \url{https://huggingface.co/HojoAI/Hojo-ASR-V1}, 2026.

\bibitem[Lin et~al.(2026)Lin, Wang, Cai, and Zeng]{lin2026opd}
Yu~Lin, Yiming Wang, Runyuan Cai, and Xiaodong Zeng.
\newblock Data-efficient on-policy distillation for automatic speech
  recognition.
\newblock \emph{arXiv preprint arXiv:2605.28139}, 2026.

\bibitem[{IBM Granite}(2026)]{ibm2026granite50}
{IBM Granite}.
\newblock {granite-speech-5.0-470m-turboctc} model card.
\newblock
  \url{https://huggingface.co/ibm-granite/granite-speech-5.0-470m-turboctc},
  2026.

\bibitem[An et~al.(2025)An, Chen, Chen, Deng, Du, Gao, Gao, Gong, Li, Li,
  et~al.]{an2025funasr}
Keyu An, Yanni Chen, Zhigao Chen, Chong Deng, Zhihao Du, Changfeng Gao, Zhifu
  Gao, Bo~Gong, Xiangang Li, Yabin Li, et~al.
\newblock {Fun-ASR} technical report.
\newblock \emph{arXiv preprint arXiv:2509.12508}, 2025.

\bibitem[Peng et~al.(2026)Peng, Yu, Chang, Wang, Dong, Hao, Tu, Yang, Wang, Xu,
  et~al.]{peng2026vibevoiceasr}
Zhiliang Peng, Jianwei Yu, Yaoyao Chang, Zilong Wang, Li~Dong, Yingbo Hao,
  Yujie Tu, Chenyu Yang, Wenhui Wang, Songchen Xu, et~al.
\newblock {VibeVoice-ASR} technical report.
\newblock \emph{arXiv preprint arXiv:2601.18184}, 2026.

\bibitem[Peng et~al.(2025)Peng, Shakeel, Sudo, Chen, Tian, Lin, and
  Watanabe]{peng2025owsmv4}
Yifan Peng, Muhammad Shakeel, Yui Sudo, William Chen, Jinchuan Tian, Chyi-Jiunn
  Lin, and Shinji Watanabe.
\newblock {OWSM} v4: Improving open whisper-style speech models via data
  scaling and cleaning.
\newblock In \emph{Interspeech}, 2025.
\newblock \doi{10.21437/Interspeech.2025-1062}.

\bibitem[{Omnilingual ASR team}(2025)]{omnilingual2025}
{Omnilingual ASR team}.
\newblock {Omnilingual ASR}: Open-source multilingual speech recognition for
  1600+ languages.
\newblock \emph{arXiv preprint arXiv:2511.09690}, 2025.

\bibitem[{Mistral AI}(2026)]{mistral2026voxtralrealtime}
{Mistral AI}.
\newblock {Voxtral Realtime}.
\newblock \emph{arXiv preprint arXiv:2602.11298}, 2026.

\bibitem[{NVIDIA}(2026{\natexlab{b}})]{nvidia2026nemotron35}
{NVIDIA}.
\newblock {Nemotron 3.5 ASR} model card.
\newblock \url{https://huggingface.co/nvidia/nemotron-3.5-asr-streaming-0.6b},
  2026{\natexlab{b}}.

\bibitem[{Gemma Team}(2026)]{gemmateam2026gemma4}
{Gemma Team}.
\newblock {Gemma 4} technical report.
\newblock \emph{arXiv preprint arXiv:2607.02770}, 2026.

\bibitem[{Banafo}(2026)]{banafo2026kroko}
{Banafo}.
\newblock {Kroko-ASR-XL-EN-Offline} model card.
\newblock \url{https://huggingface.co/Banafo/Kroko-ASR-XL-EN-Offline}, 2026.

\bibitem[{SoundsGood AI}(2026)]{soundsgoodai2026zipformerxl}
{SoundsGood AI}.
\newblock {Zipformer CR-CTC Transducer XL 290M} model card.
\newblock
  \url{https://huggingface.co/soundsgoodai/Zipformer-cr-ctc-transducer-XL-290M},
  2026.

\bibitem[Yao et~al.(2025)Yao, Kang, Yang, Kuang, Guo, Zhu, Jin, Li, Lin, and
  Povey]{yao2025crctc}
Zengwei Yao, Wei Kang, Xiaoyu Yang, Fangjun Kuang, Liyong Guo, Han Zhu, Zengrui
  Jin, Zhaoqing Li, Long Lin, and Daniel Povey.
\newblock {CR-CTC}: Consistency regularization on {CTC} for improved speech
  recognition.
\newblock In \emph{International Conference on Learning Representations
  (ICLR)}, 2025.

\bibitem[{Applied Brain Research}(2026)]{abr2026niagara}
{Applied Brain Research}.
\newblock niagara-batch.en state space model cards.
\newblock \url{https://huggingface.co/abr-ai}, 2026.

\bibitem[Liu et~al.(2026)Liu, Moratelli, Hashmi, Zolfaghari, Jain, Lu, Park,
  and Nazir]{liu2026cafe}
Tianchi Liu, Nicholas Moratelli, Khurram~Azeem Hashmi, Mohammadreza Zolfaghari,
  Rishabh Jain, Louis Lu, Changdae Park, and Amril Nazir.
\newblock {CAFE}: Confining feature distillation to language-routed adapters
  for compact multilingual automatic speech recognition.
\newblock \emph{arXiv preprint arXiv:2610.19134}, 2026.

\bibitem[King et~al.(2025)King, Sabra, Kudlur, Wang, and
  Warden]{king2025flavors}
Evan King, Adam Sabra, Manjunath Kudlur, James Wang, and Pete Warden.
\newblock Flavors of {Moonshine}: Tiny specialized {ASR} models for edge
  devices.
\newblock \emph{arXiv preprint arXiv:2509.02523}, 2025.

\bibitem[Meng et~al.(2025)Meng, Li, Lin, Pu, Wang, Du, Shao, Huang, Li, and
  Zhang]{meng2025dolphin}
Yangyang Meng, Jinpeng Li, Guodong Lin, Yu~Pu, Guanbo Wang, Hu~Du, Zhiming
  Shao, Yukai Huang, Ke~Li, and Wei-Qiang Zhang.
\newblock Dolphin: A large-scale automatic speech recognition model for
  {Eastern} languages.
\newblock \emph{arXiv preprint arXiv:2503.20212}, 2025.

\bibitem[Mach{\'a}{\v{c}}ek et~al.(2023)Mach{\'a}{\v{c}}ek, Dabre, and
  Bojar]{machacek2023whisperstreaming}
Dominik Mach{\'a}{\v{c}}ek, Raj Dabre, and Ond{\v{r}}ej Bojar.
\newblock Turning whisper into real-time transcription system.
\newblock In \emph{IJCNLP-AACL System Demonstrations}, 2023.
\newblock arXiv:2307.14743.

\bibitem[{GilgameshWind}(2026)]{xasr2026}
{GilgameshWind}.
\newblock {X-ASR-zh-en} model card.
\newblock \url{https://huggingface.co/GilgameshWind/X-ASR-zh-en}, 2026.

\bibitem[{Xiaomi AI Lab Next-gen Kaldi team}(2026)]{kang2026zipformersmall}
{Xiaomi AI Lab Next-gen Kaldi team}.
\newblock Small streaming {Zipformer} ({Chinese}--{English}).
\newblock \url{https://huggingface.co/pkufool/zipformer-small-streaming}, 2026.

\bibitem[{csukuangfj (Hugging Face)}(2025)]{csukuangfj2025zipformerctczh}
{csukuangfj (Hugging Face)}.
\newblock Streaming {Zipformer} small {CTC} ({Chinese}).
\newblock
  \url{https://huggingface.co/csukuangfj/icefall-streaming-zipformer-small-ctc-zh-2025-04-01},
  2025.

\bibitem[{marcoyang (Hugging Face)}(2023)]{marcoyang2023zipformer14m}
{marcoyang (Hugging Face)}.
\newblock Streaming {Zipformer} {Chinese} 14m.
\newblock
  \url{https://huggingface.co/marcoyang/sherpa-ncnn-streaming-zipformer-zh-14M-2023-02-23},
  2023.

\bibitem[{Moonshine AI}(2026)]{moonshine2026streaming}
{Moonshine AI}.
\newblock {Moonshine Streaming} model cards.
\newblock \url{https://huggingface.co/moonshine-ai/moonshine-streaming-tiny},
  2026.

\bibitem[{Alpha Cephei}(2025)]{alphacephei_vosk}
{Alpha Cephei}.
\newblock Vosk speech recognition models.
\newblock \url{https://alphacephei.com/vosk/models}, 2025.

\bibitem[{LLM-Core-Team Xiaomi}(2026)]{xiaomi2026mimo}
{LLM-Core-Team Xiaomi}.
\newblock {MiMo-V2.5-ASR}: Robust speech recognition across languages,
  dialects, and complex acoustic scenarios.
\newblock \url{https://github.com/XiaomiMiMo/MiMo-V2.5-ASR}, 2026.

\bibitem[Gao et~al.(2023)Gao, Li, Wang, Luo, Shi, Chen, Li, Zuo, Du, Xiao, and
  Zhang]{gao2023funasr}
Zhifu Gao, Zerui Li, Jiaming Wang, Haoneng Luo, Xian Shi, Mengzhe Chen, Yabin
  Li, Lingyun Zuo, Zhihao Du, Zhangyu Xiao, and Shiliang Zhang.
\newblock {FunASR}: A fundamental end-to-end speech recognition toolkit.
\newblock In \emph{Interspeech}, 2023.
\newblock arXiv:2305.11013.

\bibitem[{AudenAI}(2025)]{auden2025asrzhen}
{AudenAI}.
\newblock auden-asr-zh-en model card.
\newblock \url{https://huggingface.co/AudenAI/auden-asr-zh-en}, 2025.

\bibitem[{Alibaba DAMO Academy}(2022)]{damo2022paraformer}
{Alibaba DAMO Academy}.
\newblock Paraformer speech recognition, {Mandarin}, general, 16\,khz, offline
  (vocab 8358).
\newblock
  \url{https://modelscope.cn/models/iic/speech_paraformer_asr_nat-zh-cn-16k-common-vocab8358-tensorflow1},
  2022.

\bibitem[{desh2608 (Hugging Face)}(2023)]{desh2023zipformer20m}
{desh2608 (Hugging Face)}.
\newblock {LibriSpeech} pruned\_transducer\_stateless7\_streaming (small).
\newblock
  \url{https://huggingface.co/desh2608/icefall-asr-librispeech-pruned-transducer-stateless7-streaming-small},
  2023.

\bibitem[{MOSI.AI}(2026)]{mosi2026moss}
{MOSI.AI}.
\newblock {MOSS} transcribe diarize technical report.
\newblock \emph{arXiv preprint arXiv:2601.01554}, 2026.

\bibitem[Gandhi et~al.(2023)Gandhi, von Platen, and
  Rush]{gandhi2023distilwhisper}
Sanchit Gandhi, Patrick von Platen, and Alexander~M. Rush.
\newblock {Distil-Whisper}: Robust knowledge distillation via large-scale
  pseudo labelling.
\newblock \emph{arXiv preprint arXiv:2311.00430}, 2023.

\bibitem[{Fermion Research}(2026)]{fermion2026phonon2}
{Fermion Research}.
\newblock {Phonon-2} model card.
\newblock \url{https://huggingface.co/FermionResearch/Phonon-2}, 2026.

\bibitem[{\.Z}elasko et~al.(2025){\.Z}elasko, Dhawan, Galvez, Puvvada, Pasad,
  Koluguri, Hu, Lavrukhin, Balam, and Ginsburg]{zelasko2025canaryflash}
Piotr {\.Z}elasko, Kunal Dhawan, Daniel Galvez, Krishna~C. Puvvada, Ankita
  Pasad, Nithin~Rao Koluguri, Ke~Hu, Vitaly Lavrukhin, Jagadeesh Balam, and
  Boris Ginsburg.
\newblock Training and inference efficiency of encoder-decoder speech models.
\newblock \emph{arXiv preprint arXiv:2503.05931}, 2025.

\bibitem[{NVIDIA}(2023)]{nvidia2023conformerctc}
{NVIDIA}.
\newblock {NVIDIA Conformer-CTC} ({en-US}) model cards.
\newblock \url{https://huggingface.co/nvidia/stt_en_conformer_ctc_small}, 2023.

\bibitem[Kriman et~al.(2020)Kriman, Beliaev, Ginsburg, Huang, Kuchaiev,
  Lavrukhin, Leary, Li, and Zhang]{kriman2020quartznet}
Samuel Kriman, Stanislav Beliaev, Boris Ginsburg, Jocelyn Huang, Oleksii
  Kuchaiev, Vitaly Lavrukhin, Ryan Leary, Jason Li, and Yang Zhang.
\newblock {QuartzNet}: Deep automatic speech recognition with {1D} time-channel
  separable convolutions.
\newblock In \emph{ICASSP}, 2020.
\newblock \doi{10.1109/ICASSP40776.2020.9053889}.

\bibitem[Baevski et~al.(2020)Baevski, Zhou, Mohamed, and
  Auli]{baevski2020wav2vec2}
Alexei Baevski, Henry Zhou, Abdelrahman Mohamed, and Michael Auli.
\newblock wav2vec 2.0: A framework for self-supervised learning of speech
  representations.
\newblock In \emph{Advances in Neural Information Processing Systems
  (NeurIPS)}, 2020.
\newblock arXiv:2006.11477.

\bibitem[Majumdar et~al.(2021)Majumdar, Balam, Hrinchuk, Lavrukhin, Noroozi,
  and Ginsburg]{majumdar2021citrinet}
Somshubra Majumdar, Jagadeesh Balam, Oleksii Hrinchuk, Vitaly Lavrukhin, Vahid
  Noroozi, and Boris Ginsburg.
\newblock Citrinet: Closing the gap between non-autoregressive and
  autoregressive end-to-end models for automatic speech recognition.
\newblock \emph{arXiv preprint arXiv:2104.01721}, 2021.

\bibitem[{igorktech}(2026)]{igorktech2026femto}
{igorktech}.
\newblock femto-asr model card.
\newblock \url{https://huggingface.co/igorktech/femto-asr}, 2026.

\bibitem[{AuroraAI Research}(2026)]{aurora2026asr}
{AuroraAI Research}.
\newblock {AuroraASR-1M} model card.
\newblock \url{https://huggingface.co/AuroraAI-Research/AuroraASR-1M}, 2026.

\end{thebibliography}
\end{document}